\pdfoutput=1
\documentclass[letterpaper,twocolumn,10pt]{article}
\usepackage{usenix2019_v3}

\usepackage{amsmath}
\usepackage{amssymb}
\usepackage{booktabs}
\usepackage{longtable}
\usepackage{colortbl}
\usepackage{multirow}
\usepackage{graphicx}
\usepackage{subcaption}
\usepackage{xspace}
\usepackage{paralist}
\usepackage[inline, shortlabels]{enumitem}
\usepackage{pifont}

\usepackage[frozencache,cachedir=.]{minted}

\usepackage{tikz}
\usepackage[most]{tcolorbox}

\usetikzlibrary{arrows}
\usetikzlibrary{shapes}
\usetikzlibrary{calc}
\usetikzlibrary{positioning}
\usetikzlibrary{fit}
\usetikzlibrary{backgrounds}
\usetikzlibrary{tikzmark}

\definecolor{darkgray}{gray}{0.30}
\definecolor{ddarkgray}{gray}{0.85}
\definecolor{light-gray}{gray}{0.91}
\definecolor{violet}{rgb}{0.56, 0.0, 1.0}
\definecolor{forestgreen}{rgb}{0.13, 0.55, 0.13}
\definecolor{mygray}{rgb}{0.5,0.5,0.5}

\definecolor[named]{ACMBlue}{cmyk}{1,0.1,0,0.1}
\definecolor[named]{ACMYellow}{cmyk}{0,0.16,1,0}
\definecolor[named]{ACMOrange}{cmyk}{0,0.42,1,0.01}
\definecolor[named]{ACMRed}{cmyk}{0,0.90,0.86,0}
\definecolor[named]{ACMLightBlue}{cmyk}{0.49,0.01,0,0}
\definecolor[named]{ACMGreen}{cmyk}{0.20,0,1,0.19}
\definecolor[named]{ACMPurple}{cmyk}{0.55,1,0,0.15}
\definecolor[named]{ACMDarkBlue}{cmyk}{1,0.58,0,0.21}
\definecolor[named]{PaleGreen}{RGB}{196, 255, 231}
\definecolor[named]{PaleOrange}{RGB}{255, 213, 169}

\definecolor{ipurple}{HTML}{E5D8F3}
\definecolor{igreen}{HTML}{C2F4CF}
\definecolor{ired}{HTML}{AE0428}
\definecolor{iblue}{HTML}{3E74D1}
\definecolor{ilgray}{HTML}{E3E3E3}
\definecolor{idgray}{HTML}{747474}

\newcommand{\ie}{\emph{i.e.}\xspace}

\newcommand{\eg}{\emph{e.g.}\xspace}

\newcommand{\etal}{\emph{et~al.}\xspace}

\newcommand{\cf}{\textit{cf.}\xspace}

\newcommand{\tname}[1]{#1\xspace}

\newcommand{\veil}{\tname{Veil}}
\newcommand{\velvet}{\tname{Velvet}}

\newcommand{\lean}{\tname{Lean}}
\newcommand{\mathlib}{\tname{Mathlib}}

\newcommand{\coq}{\tname{Rocq}}

\newcommand{\ivy}{\tname{Ivy}}
\newcommand{\mypyvy}{\tname{mypyvy}}
\newcommand{\dafny}{\tname{Dafny}}
\newcommand{\verus}{\tname{Verus}}
\newcommand{\tla}{\tname{TLA$^{+}$}}
\newcommand{\tlc}{\tname{TLC}}
\newcommand{\tlaps}{\tname{TLAPS}}
\newcommand{\tlapsbench}{\tname{TLAPS-Bench}}
\newcommand{\apalache}{\tname{Apalache}}
\newcommand{\quint}{\tname{Quint}}
\newcommand{\ithreedp}{\tname{I3DP}}

\newcommand{\duoai}{\tname{DuoAI}}
\newcommand{\basilisk}{\tname{Basilisk}}
\newcommand{\kondo}{\tname{Kondo}}
\newcommand{\swiss}{\tname{SWISS}}

\newcommand{\ironfleet}{\tname{IronFleet}}
\newcommand{\verdi}{\tname{Verdi}}

\def\veilkeywords{veil,module,enum,individual,relation,function,action,%
after_init,require,assert,assume,pick,invariant,safety,ghost,immutable,end,mut,%
sat,unsat,trace,any,actions,procedure,termination,assumption,param,type,%
transition,instantiate,prove_on_instantiation,model_check,temporal,veil_temporal_def,veil_temporal_lemma,%
prove_veil_temporal_lemma,prove_temporal_by,structure}
\newcommand{\code}[1]{\mintinline[fontsize=\small,escapeinside=||,extrakeywords=\veilkeywords]{lean4}{#1}}

\definecolor{kwcolor}{HTML}{214A87}

\newcommand{\head}[1]{\emph{#1}}

\newcommand{\xmark}{\ding{55}}

\newtcolorbox{rqbox}{colback=gray!8, colframe=black!40, boxrule=0.4pt,
  arc=2pt, left=5pt, right=5pt, top=3pt, bottom=3pt,
  before skip=4pt, after skip=4pt}
\newcommand{\answer}[1]{\vspace{2pt}\noindent\textbf{Answer to {#1}.}}

\DeclareUnicodeCharacter{2081}{\textsubscript{1}}
\DeclareUnicodeCharacter{2082}{\textsubscript{2}}

\hypersetup{colorlinks, linkcolor=ACMDarkBlue, citecolor=ACMPurple, urlcolor=ACMDarkBlue}
\DeclareUrlCommand\path{\urlstyle{same}} %

\newlength{\challengeskip}
\newcommand{\challenge}[1]{\par\vspace{\challengeskip}\noindent\textbf{#1}\hspace{0.6em}}
\newcommand{\challengesend}{\par\vspace{\challengeskip}}

\makeatletter
\newcommand{\tightparagraphs}[1][0.5ex]{%
  \renewcommand\paragraph{\@startsection{paragraph}{4}{\z@}%
    {#1 \@plus .4ex \@minus .2ex}{-1em}{\normalfont\normalsize\bfseries}}}
\makeatother
\tightparagraphs

\makeatletter
\renewcommand\subsection{\@startsection{subsection}{2}{\z@}%
  {-1.2ex \@plus -.4ex \@minus -.2ex}{0.7ex \@plus .2ex}{\normalfont\large\bfseries}}
\makeatother

\makeatletter
\renewcommand\section{\@startsection{section}{1}{\z@}%
  {-3.5ex \@plus -1ex \@minus -.2ex}{1.2ex \@plus .2ex}{\reset@font\large\bf}}
\makeatother

\newminted[leancode]{lean4}{xleftmargin=8pt,fontsize=\scriptsize,escapeinside=||,linenos=true,numbersep=4pt,extrakeywords=\veilkeywords}
\newminted[leancodex]{lean4}{xleftmargin=0pt,fontsize=\footnotesize,escapeinside=||,linenos=false,extrakeywords=\veilkeywords}
\newcommand{\kwphantom}[1]{\phantom{\PYG{k+kn}{#1}}}
\newcommand{\codebar}{\PYG{n+nb+bp}{\hbox to \fontcharwd\font`a{\hss\char124\hss}}}

\makeatletter
\newcommand{\difftight}{\def\@listi{\leftmargin\leftmargini\topsep\z@\partopsep\z@\parsep\z@\itemsep\z@}\let\@listI\@listi\@listi\parskip\z@}
\makeatother

\newminted[abscode]{lean4}{xleftmargin=13pt,fontsize=\scriptsize,escapeinside=||,linenos=false,extrakeywords=\veilkeywords}
\newlength{\absagbase}
\newlength{\absagunit}
\newcommand{\ag}[1][1]{\rule{0pt}{\dimexpr\absagbase+#1\absagunit\relax}}
\definecolor{abs1}{RGB}{213,94,0}    \colorlet{abs1txt}{white} %
\definecolor{abs2}{RGB}{204,121,167} \colorlet{abs2txt}{black} %
\definecolor{abs3}{RGB}{230,159,0}   \colorlet{abs3txt}{black} %
\definecolor{abs4}{RGB}{0,158,115}   \colorlet{abs4txt}{white} %
\definecolor{abs5}{RGB}{0,0,0}       \colorlet{abs5txt}{white} %
\definecolor{abs6}{RGB}{0,114,178}   \colorlet{abs6txt}{white} %
\newcommand{\tm}[1]{\tikzmark{#1}}
\tikzset{abscirc/.style={circle,fill=#1,draw=white,line width=.6pt,text=#1txt,inner sep=0pt,
  minimum size=8pt,text height=3.1pt,text depth=0pt,
  font=\sffamily\bfseries\fontsize{6}{6}\selectfont}}
\DeclareRobustCommand{\abscircle}[2]{\tikz[baseline=-2.1pt]\node[abscirc=#1]{#2};}
\newcommand{\absstep}[1]{\abscircle{abs#1}{#1}}
\newcommand{\absbox}[5]{%
  \coordinate (m#3) at (pic cs:#3); \coordinate (m#4) at (pic cs:#4); \coordinate (m#5) at (pic cs:#5);
  \node[draw=#1,fill=#1!10,line width=.6pt,rounded corners=2.5pt,inner sep=0pt,#2,
        fit={($(m#3)+(-2pt,6.4pt)$) ($(m#4 |- m#5)+(2pt,-2.8pt)$)}] (box#3) {};}
\newcommand{\abslabel}[3]{\node[abscirc=#1] at ($(box#2.west)+(-6.2pt,0)$) {#3};}
\newcommand{\absarrow}[5][.5]{\draw[-stealth,#2,line width=.7pt]
  (box#3.east) -- ($(box#3.east -| {pic cs:absgutL})+(2pt,0)$)
  to[out=0,in=180] node[pos=#1,abscirc=#2]{#5} ($(box#4.west -| {pic cs:absgutR})+(-1pt,0)$) -- (box#4.west);}

\setlist[itemize]{leftmargin=*,topsep=2pt,itemsep=1pt,parsep=0pt}
\setlist[enumerate]{leftmargin=*,topsep=2pt,itemsep=1pt,parsep=0pt}

\begin{document}

\title{\Large \bf Efficient Multi-modal Verification of Distributed Protocols}

\ifdefined\anonymous
\author{}
\else
\author{
{\rm Yueyang Feng$^1$ \quad Qiyuan Zhao$^1$ \quad Dipesh Kafle$^1$ \quad George P\^{\i}rlea$^{1,2}$}\\[2pt]
{\rm Vasilii Nesterov$^1$ \quad Riyaz Ahuja$^2$ \quad Linard Arquint$^1$ \quad Ilya Sergey$^{1,2}$}\\[4pt]
$^1$National University of Singapore \qquad $^2$\&Truth
}
\fi
\date{}

\maketitle

\begin{abstract}
Formally verifying distributed protocols has traditionally required months of
expert effort. Large language models~(LLMs) have accelerated this process, but
existing protocol verifiers limit what they can do: on large protocols, these
verifiers give slow and inconclusive feedback on candidate inductive
invariants, and proofs that need mathematical reasoning are beyond the reach
of their SMT solvers.

We address these challenges with a multi-modal verifier, which combines
dynamic validation and SMT-based automation with an interactive theorem prover. We build on \veil, a multi-modal verifier in \lean. To simplify invariant inference, we
let the agent rewrite a protocol into more abstract versions, and develop
\lean tactics that automate the refinement proofs carrying safety properties
back to the original. To make SMT reasoning efficient, we shrink SMT
queries by premise selection and goal framing, and encode protocols with
type classes, so that an agent can apply the solver inside \lean and fall back to
interactive proofs with
mathematical libraries where the solver fails. To prove liveness, which prior agentic verifiers
largely ignore, we add a temporal proof mode to \veil.

We evaluate our system on safety and liveness properties of a diverse suite of
distributed protocols, including consensus algorithms and Byzantine
fault-tolerant protocols. It solves more verification
tasks than the state of the art at lower cost, and uncovers three previously
unknown property violations in \tlapsbench, a challenging verification benchmark.
\end{abstract}

\vspace{-5pt}

\section{Introduction}
\label{sec:intro}

Distributed protocols for consensus, replication, and transaction commit are at
the heart of modern infrastructure, and errors in their design are subtle yet
not infrequent~\cite{PirleaBugsList}.
To avoid those, practitioners specify protocols formally, most often in
\tla~\cite{Lamport02}, and exhaustively model-check them on small
instances~\cite{NewcombeRZMBD15}.
Such exhaustive testing, however, says nothing about the system states it does not
explore.
Instead, a formal \emph{proof} covers all of them but requires an \emph{inductive
invariant}: a strengthening of the desired property that is preserved by every
transition of the protocol.
Finding one has traditionally dominated the cost of verification, which for
systems such as \ironfleet~\cite{HawblitzelHKLPR15} and
\verdi~\cite{WilcoxWPTWEA15,WoosWATEA16} was measured in person-years of proof
effort by verification experts.

Two developments aim to reduce this cost.
The first is automated invariant
inference~\cite{Ma-al:SOSP19,Hance-al:NSDI21,yao2021distai,YaoTGN22,Goel-al:NFM21,Koenig-al:TACAS22,YangPS25},
which searches the space of first-order formulas for an invariant that an SMT
solver accepts.
These tools are fully automatic, but only for protocols specified in a decidable
fragment of first-order logic, a discipline that requires an expert to
re-encode the protocol~\cite{Padon-al:OOPSLA17}; tools that go beyond the
fragment leave the proof of safety to the user~\cite{ZhangHKCP24,Zhang-al:OSDI25}.
The second development is using large language models~(LLMs).
Given a verifier to interact with, coding agents can discover invariants and
write proofs for unmodified industrial specifications, such as those of etcd
Raft and ZooKeeper, with no human in the loop~\cite{TLAPSBench}, or propose the
clauses for a symbolic invariant search~\cite{CaoWYWCM26}.

Yet these results are costly.
On \tlapsbench~\cite{TLAPSBench}, the best of twelve configurations of a
frontier agent proves 31 of the 70 targets of its twelve hardest
specifications for the \tla Proof System (\tlaps)~\cite{CousineauDLMRV12},
within two million output tokens per specification.
With Claude Opus 5.5 and twelve hours, the same harness proves most of them
in our experiments, at up to \$120 each (\autoref{sec:evaluation}).
\tlaps turns each theorem into a single large proof obligation, which its
backends, mostly SMT solvers, rarely discharge: the agent passed it on whole
in 537 attempts reported in that study, so the agent has to decompose the proof
by hand first.
\ithreedp~\cite{CaoWYWCM26} sidesteps the problem by checking candidate
invariants on a finite instance.
Even there, one inductiveness query can take over five minutes, and the proof
for arbitrary instances remains a separate \tlaps effort.
All these efforts focus on \emph{safety} properties, largely ignoring
\emph{liveness} ones: \ithreedp does not address liveness at all, and in
\tlapsbench only a few of the specifications come with liveness targets under
fairness assumptions.

We argue that these challenges in both expressivity and scalability have a
common cause, which a stronger AI model does not remove.
In all the systems above the verifier is a \emph{fixed tool}: its logic,
backends, and the trusted translations between them are given.
Whatever the tool does not automate, the agent has to do by itself, and it pays
for it in tokens, by, \eg, cutting a proof into solver-sized pieces and deciding
that an invariant is wrong when a solver has merely timed out.

There is an alternative to a fixed tool.
A recent line of work builds verifiers \emph{as libraries} within a
general-purpose proof assistant~\cite{VeilPaper,LoomPOPL26,VelvetPaper26}.
Such verifiers are \emph{multi-modal}: testing, SMT-based automation, and
interactive proofs work with a single definition and are connected by
machine-checked theorems.
\veil~\cite{VeilPaper} is a verifier of this kind for distributed protocols,
embedded in \lean~4~\cite{MouraUllrich21}.
A candidate invariant in \veil can be refuted by a TLC-style explicit-state
model checker~\cite{YuML99,Lace26}, checked for all instances by an SMT solver,
and, where the solver fails, proved interactively with the help of \lean's
libraries.
Just as importantly, a \lean library can be extended without increasing the
trusted computing base (TCB): a new proof principle is a \lean theorem, and its
automation is a \lean tactic, whose results the kernel checks.

\veil alone does not deliver ``push-button'' verification.
Its automation only discharges proofs about protocols phrased in the relational
style that SMT solvers favour~\cite{PiskacMB10}. Moreover, neither the original 
\veil~\cite{VeilPaper} nor its more recent versions~\cite{LoomPOPL26} supported liveness proofs.
Given these limitations, an agent working with a \veil specification written in a natural style, with an explicit
network, sequences, and counted quorums, faces three~challenges,
however capable the AI model is.

\challenge{Challenge 1: faithful specifications have large invariants.}
A specification that models message loss, duplication, and per-node
bookkeeping needs an invariant that accounts for all of them, although the
safety argument rarely depends on such detail.
Each additional clause is another conjecture for the agent to try and repair
when its proof fails.

\challenge{Challenge 2: solver feedback degrades with scale.}
An invariant of $n$ clauses over a protocol with $m$ actions yields up to
$n \times m$ verification conditions, each with all $n$ clauses as premises.
On large protocols the solver times out even on goals that need only two of
them, and an inconclusive answer tells the agent nothing about what to fix.
Goals that depend on arithmetic or cardinalities, such as the intersection of
two majorities, are beyond the reach of the solver altogether.

\challenge{Challenge 3: no support for liveness proofs.}
Proving a liveness claim may require the agent to rewrite temporal formulas,
apply a progress rule under a fairness assumption, or show that a well-founded
rank decreases with each progress step until the goal is reached.
Earlier versions of \veil lacked dedicated proof infrastructure and automation
for this kind of temporal reasoning, leaving it entirely to the agent.

\challengesend
We turn \veil into a system that addresses these challenges.
Our key idea is to spend the agent's tokens only on decisions that
require insight, \ie, which abstraction to try and which invariant to
conjecture, and to have the verifier discharge everything else through automated, symbolic proof
machinery implemented on top of \lean.
For Challenge~1, the agent does not infer the invariant of the given protocol
directly: it first rewrites the protocol into a more abstract one, \eg, by replacing a lossy network with the set of messages ever sent.
Each rewrite is a refinement step, whose simulation proof our \lean tactics
construct with little or no help from the agent.
The invariant is then inferred for the abstract protocol, and refinement carries
the safety property back to the original: an \emph{abstraction round-trip}.
For Challenge~2, \emph{premise selection} and \emph{goal framing} cut each SMT
query down to the clauses and state components it depends on, and a \lean
type-class-based encoding of protocols lets a goal move between the solver and
\mathlib~\cite{mathlib20} proofs unchanged.
For Challenge~3, we integrate Lentil~\cite{Lentil}, our \lean library for
linear temporal logic (LTL)~\cite{Pnueli77}, into \veil, with its syntax,
theorems, and proof mode for liveness properties.
We add tactics that discharge those obligations of a liveness proof that
concern a single protocol state or transition, and commands for proving
intermediate temporal lemmas separately and reusing them by name in later
liveness proofs of the same protocol.

We evaluate our system on \tlapsbench~\cite{TLAPSBench} and on eleven Byzantine
fault-tolerant~(BFT)
protocols~\cite{Konnov26Tendermint,JehlHotStuffIvy,BertrandGRSS25,DanezisKS26,YuKS26}.
On the 94~specifications of \tlapsbench, it finds three~previously unknown
violations, confirmed by the authors of the specifications: of safety in the
ZooKeeper implementation and in
PirateShip~\cite{MishraGTGCHJ26}, and of liveness in etcd Raft.
It proves all 92~remaining verification tasks (the other
91~specifications and the safety of etcd Raft), including two that
the benchmark's \tlaps harness, with the same model, cannot prove in
twelve~hours.
On the 90~specifications that both systems prove, we spend
\$451 where the harness spends \$815~($-$45\%),
and finish 2.5$\times$ faster.
Of the BFT protocols, we verify nine and find safety violations in
published \tla models of two others, PBFT~\cite{HowardPBFTTLA} and
Tenderbake~\cite{TezEdgeTenderbake}, which had no proofs.

\newcommand{\elgapl}{\par\vspace{6pt}}
\newcommand{\elgapr}{\par\vspace{4pt}}
\begin{figure*}[t]
\hspace{7pt}%
\begin{minipage}[t]{0.445\textwidth}\difftight
\begin{leancode*}{firstnumber=1,numbersep=7pt,xleftmargin=16pt}
type node |\label{line:decl_begin}|
immutable individual all : Finset node |\label{line:all}|
enum Role = {follower, candidate, leader}
\end{leancode*}
\elgapl
\begin{leancode*}{firstnumber=last,numbersep=7pt,xleftmargin=16pt}
function term (n : node) : Nat |\label{line:state_begin}|
function role (n : node) : Role
function votedFor (n : node) : Option node
function votesGranted (n : node) : Finset node |\label{line:votes}|
\end{leancode*}
\elgapl
\begin{leancode*}{firstnumber=last,numbersep=7pt,xleftmargin=16pt}
inductive Msg = request (c : node) (t : Nat) |\label{line:net_begin}|
|\kwphantom{inductive}|     |\codebar| vote (v c : node) (t : Nat)
\end{leancode*}
\elgapl
\begin{leancode*}{firstnumber=last,numbersep=7pt,xleftmargin=16pt}
-- the network: a multiset of in-flight messages
individual network : Multiset Msg |\label{line:net_end}|
\end{leancode*}
\elgapl
\begin{leancode*}{firstnumber=last,numbersep=7pt,xleftmargin=16pt}
action timeout (c : node) { |\label{line:timeout}|
  require role c |$\neq$| leader
  term c := term c + 1;  role c := candidate
  votedFor c := some c;  votesGranted c := {c}
  network := network + {request c (term c)} }
\end{leancode*}
\end{minipage}%
\begin{minipage}[t]{\dimexpr0.555\textwidth-7pt\relax}\difftight
\begin{leancode*}{firstnumber=last,numbersep=7pt,xleftmargin=18pt}
action grant (v c : node) (t : Nat) { |\label{line:grant}|
  require request c t |$\in$| network
  require t > term v |$\lor$| (t = term v |$\land$| votedFor v = none)
  term v := t;  role v := follower;  votedFor v := some c
  network := network + {vote v c t} }
\end{leancode*}
\elgapr
\begin{leancode*}{firstnumber=last,numbersep=7pt,xleftmargin=18pt}
action collect (c v : node) { |\label{line:collect}|
  require role c = candidate |$\land$| vote v c (term c) |$\in$| network
  network := network - {vote v c (term c)}
  votesGranted c := votesGranted c |$\cup$| {v} }
\end{leancode*}
\elgapr
\begin{leancode*}{firstnumber=last,numbersep=7pt,xleftmargin=18pt}
action becomeLeader (c : node) { |\label{line:win}|
  require role c = candidate
  require 2 * |$\lvert$|votesGranted c|$\rvert$| > |$\lvert$|all|$\rvert$| |\label{line:majority}|
  role c := leader }
\end{leancode*}
\elgapr
\begin{leancode*}{firstnumber=last,numbersep=7pt,xleftmargin=18pt}
action drop (m |$\in$| network) { network := network - {m} } |\label{line:drop}|
action duplicate (m |$\in$| network) { network := network + {m} } |\label{line:actions_end}|
\end{leancode*}
\elgapr
\begin{leancode*}{firstnumber=last,numbersep=7pt,xleftmargin=18pt}
safety [election_safety] |\label{line:safety}|
  role L1 = leader |$\land$| role L2 = leader |$\land$| term L1 = term L2 |$\to$| L1 = L2 |\label{line:props_end}|
\end{leancode*}
\end{minipage}
\vspace{2pt}
\caption{Leader election in \veil with an unreliable network and counted
  majorities (initialisation is omitted).}
\label{fig:election}
\vspace{1pt}%
\end{figure*}

\paragraph{Contributions.}
We make the following contributions:
\begin{itemize}
\item An agentic pipeline that infers invariants to verify protocols in a
  \emph{natural style} (explicit networks, sequences, counted quorums), with
  proofs checked by \lean~(\autoref{sec:overview}).

\item The \emph{abstraction round-trip} technique for cheaper invariant
  inference: \lean tactics that prove refinement between a protocol and its more
  abstract versions, allowing us to transfer safety properties back to the
  original protocol~(\autoref{sec:abstraction}).

\item Extensions to \veil for scalability: premise selection, goal framing,
  and a type-class-based encoding, which keep proof search tractable on large
  protocols~(\autoref{sec:harness}).

\item The integration of our LTL proof mode into \veil, with tactics that
  automate temporal proof steps and support for proving and reusing
  intermediate temporal lemmas~(\autoref{sec:temporal}).

\item An evaluation on the 94 protocols of
  \tlapsbench~\cite{TLAPSBench}, which finds three previously unknown violations in the benchmark,
  with an ablation study of our approach~(\autoref{sec:evaluation}).

\item Case studies on eleven BFT protocols ported to \veil: safety proofs
  for nine of them, and previously unknown violations in the published models
  of the other two~(\autoref{sec:case-studies}).
\end{itemize}

\section{Overview}
\label{sec:overview}

We give a tour of our verification approach using a Raft-style leader election
protocol~\cite{OngaroO14}, shown in \autoref{fig:election}.

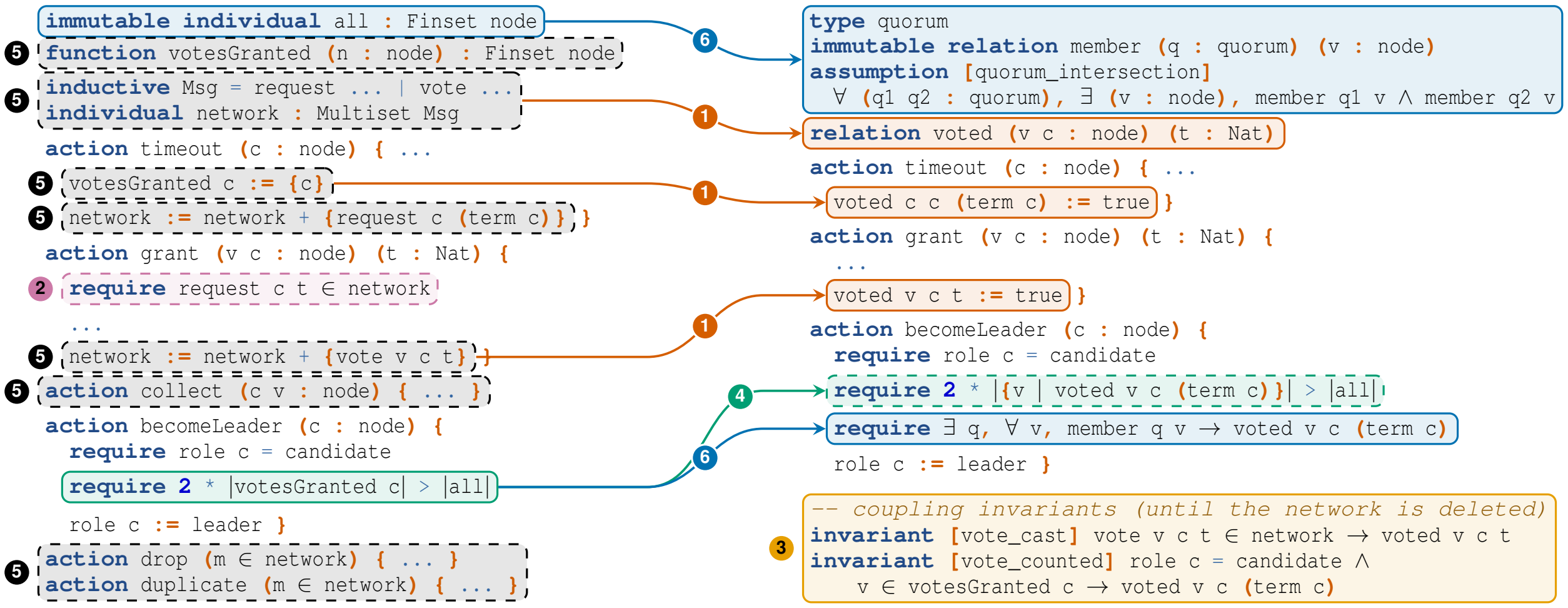
\begin{figure*}[t]
\raggedright
\begin{tikzpicture}[remember picture,overlay]
  \absbox{abs6}{}{Lall}{Lalle}{Lall}
  \absbox{abs5}{dashed}{Lvg}{Lvge}{Lvg}     \abslabel{abs5}{Lvg}{5}
  \absbox{abs5}{dashed}{Lnet}{Lnete}{Lnetb} \abslabel{abs5}{Lnet}{5}
  \absbox{abs5}{dashed}{Lself}{Lselfe}{Lself} \abslabel{abs5}{Lself}{5}
  \absbox{abs5}{dashed}{Lreq}{Lreqe}{Lreq}  \abslabel{abs5}{Lreq}{5}
  \absbox{abs2}{dashed}{Lrcv}{Lrcve}{Lrcv}  \abslabel{abs2}{Lrcv}{2}
  \absbox{abs5}{dashed}{Lsend}{Lsende}{Lsend} \abslabel{abs5}{Lsend}{5}
  \absbox{abs5}{dashed}{Lcol}{Lcole}{Lcol}  \abslabel{abs5}{Lcol}{5}
  \absbox{abs4}{}{Lmaj}{Lmaje}{Lmaj}
  \absbox{abs5}{dashed}{Ldrop}{Ldrope}{Ldropb} \abslabel{abs5}{Ldrop}{5}
  \absbox{abs6}{}{Rq}{Rqe}{Rqb}
  \absbox{abs1}{}{Rvoted}{Rvotede}{Rvoted}
  \absbox{abs1}{}{Rself}{Rselfe}{Rself}
  \absbox{abs1}{}{Rsend}{Rsende}{Rsend}
  \absbox{abs4}{dashed}{Rmid}{Rmide}{Rmid}
  \absbox{abs6}{}{Rmaj}{Rmaje}{Rmaj}
  \absbox{abs3}{}{Rinv}{Rinve}{Rinvb}       \abslabel{abs3}{Rinv}{3}
  \absarrow{abs6}{Lall}{Rq}{6}
  \absarrow{abs1}{Lnet}{Rvoted}{1}
  \absarrow{abs1}{Lself}{Rself}{1}
  \absarrow{abs1}{Lsend}{Rsend}{1}
  \absarrow[.85]{abs4}{Lmaj}{Rmid}{4}
  \absarrow[.5]{abs6}{Lmaj}{Rmaj}{6}
\end{tikzpicture}%
\begin{minipage}[t]{0.38\textwidth}
\begin{abscode}
|\tm{Lall}|immutable individual all : Finset node|\tm{Lalle}|
|\ag\tm{Lvg}|function votesGranted (n : node) : Finset node|\tm{Lvge}|
|\ag\tm{Lnet}|inductive Msg = request ... |\codebar| vote ...|\tm{Lnete}|
|\tm{Lnetb}|individual network : Multiset Msg
|\ag|action timeout (c : node) { ...
|\ag|  |\tm{Lself}|votesGranted c := {c}|\tm{Lselfe}|
|\ag|  |\tm{Lreq}|network := network + {request c (term c)}|\tm{Lreqe}| }
|\ag|action grant (v c : node) (t : Nat) {
|\ag|  |\tm{Lrcv}|require request c t |$\in$| network|\tm{Lrcve}|
|\ag|  ...
|\ag|  |\tm{Lsend}|network := network + {vote v c t}|\tm{Lsende}| }
|\ag\tm{Lcol}|action collect (c v : node) { ... }|\tm{Lcole}|
|\ag|action becomeLeader (c : node) {
  require role c = candidate
|\ag|  |\tm{Lmaj}|require 2 * |$\lvert$|votesGranted c|$\rvert$| > |$\lvert$|all|$\rvert$||\tm{Lmaje}|
|\ag|  role c := leader }
|\ag\tm{Ldrop}|action drop (m |$\in$| network) { ... }
|\tm{Ldropb}|action duplicate (m |$\in$| network) { ... }|\tm{Ldrope}|
\end{abscode}
\end{minipage}\tm{absgutL}%
\hspace{0.075\textwidth}%
\tm{absgutR}\begin{minipage}[t]{0.52\textwidth}
\begin{abscode}
|\tm{Rq}|type quorum
immutable relation member (q : quorum) (v : node)
assumption [quorum_intersection]
|\tm{Rqb}|  |$\forall$| (q1 q2 : quorum), |$\exists$| (v : node), member q1 v |$\land$| member q2 v|\tm{Rqe}|
|\ag\tm{Rvoted}|relation voted (v c : node) (t : Nat)|\tm{Rvotede}|
|\ag|action timeout (c : node) { ...
|\ag|  |\tm{Rself}|voted c c (term c) := true|\tm{Rselfe}| }
|\ag|action grant (v c : node) (t : Nat) {
  ...
|\ag|  |\tm{Rsend}|voted v c t := true|\tm{Rsende}| }
|\ag|action becomeLeader (c : node) {
  require role c = candidate
|\ag|  |\tm{Rmid}|require 2 * |$\lvert$|{v |$\mid$| voted v c (term c)}|$\rvert$| > |$\lvert$|all|$\rvert$||\tm{Rmide}|
|\ag|  |\tm{Rmaj}|require |$\exists$| q, |$\forall$| v, member q v |$\to$| voted v c (term c)|\tm{Rmaje}|
|\ag|  role c := leader }
|\ag[2]\tm{Rinv}|-- coupling invariants (until the network is deleted)|\tm{Rinve}|
invariant [vote_cast] vote v c t |$\in$| network |$\to$| voted v c t
invariant [vote_counted] role c = candidate |$\land$|
|\tm{Rinvb}|    v |$\in$| votesGranted c |$\to$| voted v c (term c)
\end{abscode}
\end{minipage}
\vspace{3.5pt}
\caption{Abstracting \autoref{fig:election}: the original protocol (left) and
  its abstraction (right), abridged.
  A number names the step of \autoref{sec:ov-abstraction} that makes a change:
  \absstep{1}~a history of votes is added,
  \absstep{2}~a guard is deleted,
  \absstep{3}~coupling invariants are proved,
  \absstep{4}~counted votes are read from the history,
  \absstep{5}~dead fields are deleted, and
  \absstep{6}~majorities become abstract quorums.
  An arrow leads from original code to the code that takes over its role;
  dashed code does not appear in the final protocol.
  Our \lean tactics prove each step.}
\label{fig:abstraction}
\vspace{3pt}%
\end{figure*}

\subsection{Specifying and Validating Protocols in \veil}
\label{sec:ov-veil}

The protocol in \autoref{fig:election} is defined by its state
(lines~\ref{line:decl_begin}--\ref{line:net_end}), its actions
(lines~\ref{line:timeout}--\ref{line:actions_end}), and its properties
(lines~\ref{line:safety}--\ref{line:props_end}).

\paragraph{State.}
The state of a \veil specification consists of fields.\footnote{The syntax of
  \veil is inspired by that of \ivy~\cite{PadonMPSS16}. Defined by \lean macros,
  it is easy to change, as done, \eg, by its recent \quint
  frontend~\cite{QuintLean26}.}
A field declared as \code{individual} is a scalar, \ie, a single value of
its type, while a field declared as \code{function} maps its arguments to a
value.
In \autoref{fig:election}, the functions \code{term}, \code{role}, and
\code{votedFor} thus hold the term, role, and vote of each node
(lines~\ref{line:state_begin}--\ref{line:votes}).
\code{Finset} is the type of finite sets from \mathlib~\cite{mathlib20}: the scalar
\code{all} is the set of all nodes and is \code{immutable}
(line~\ref{line:all}), and \code{votesGranted} gives the voters that
a candidate has counted.
The network is part of the state as well, in a natural encoding as a multiset
of messages in flight (lines~\ref{line:net_begin}--\ref{line:net_end}).
A message is either a vote request \code{request c t} from a candidate~\code{c}
in term~\code{t}, or a vote \code{vote v c t} from node~\code{v} for \code{c}.

\paragraph{Actions.}
In \veil, actions are written as imperative code, using \code{require} for
preconditions and \code{:=} for state updates.
In our example, an election goes as follows.
A node starts an election with \code{timeout} (line~\ref{line:timeout}),
becoming a candidate and broadcasting a vote request.
Other nodes vote for it with \code{grant} (line~\ref{line:grant}).
A node votes at most once per term.
The candidate counts the votes it receives with \code{collect}
(line~\ref{line:collect}), and becomes the leader with \code{becomeLeader}
(line~\ref{line:win}) once a strict majority has voted for it.
The actions \code{drop} and \code{duplicate}
(lines~\ref{line:drop}--\ref{line:actions_end}) model the loss and the
duplication of messages.

\paragraph{Properties.}
The \code{safety} keyword defines a safety property of a protocol.
For our example, an important safety property is that each term has at most
one leader (line~\ref{line:safety}).
Capitalised variables are implicitly universally quantified.

\paragraph{Validation and verification.}
Safety of a protocol defined in \veil can be tested, model-checked, and verified
in a single environment.
Before finding an inductive invariant, users can catch bugs on a finite instance
with explicit-state model checking~\cite{Lace26}, or rule out short violating
executions on instances of any size with symbolic bounded model
checking~\cite{VeilPaper}.
None of this requires swapping \lean for another tool.

\subsection{Invariants of Natural Specifications}
\label{sec:ov-problem}

\looseness=-1
The desired safety property from \autoref{fig:election} follows from two facts:
(1)~a node votes \emph{at most once per term}, and (2)~every leader holds the
votes of a strict majority.
Since any two majorities intersect, two~different leaders of the same term are
impossible.

Together, these two facts are an invariant of the protocol, but not an
\emph{inductive} one, \ie, one that every action preserves from any state
satisfying it.
A candidate counts a vote when it finds a \code{vote} message in the network
(\code{collect}), and neither fact relates this message to its voter.
A state satisfying both facts may thus hold a vote for \code{c} from a node
that voted for another candidate in that term, and counting this vote can
make~\code{c} a second leader.
To rule out such spurious states, the invariant must also describe the
network, \ie, every message recording what its sender had decided.
The same holds for the votes that a candidate has already counted.
Thus, the inductive system invariant has to state these relations between messages,
voters, and votes as additional \emph{clauses}~(\cf~\autoref{fig:inv-concrete}).

The example also shows two further problems, which grow worse in real or larger
protocols.
First, the invariant is typically proportional to the size of a protocol.
Our example needs only six~clauses, but HashiCorp Raft~\cite{HashiCorpRaft}, which we
verify in \autoref{sec:evaluation}, adds log replication and
membership changes, so its invariant has 113~clauses.
At this scale, SMT solvers often fail.
Second, our example is already outside the decidable EPR
fragment~\cite{PiskacMB10}, where solvers are efficient.
Showing that two~strict majorities (line~\ref{line:majority}) share a node
requires reasoning about set cardinalities, which EPR cannot express.

\subsection{Simplifying a Protocol via Abstraction}
\label{sec:ov-abstraction}

To simplify a proof, experts often rewrite the protocol by hand, \eg, to use
history variables or abstract
quorums~\cite{Padon-al:OOPSLA17}.
The rewritten protocol is easier to verify, but it is a different protocol,
and its connection to the original has to be established independently.
Prior work uses rewrite conditions checked in EPR, whose soundness is
argued on paper~\cite{Padon-al:OOPSLA17}, or refinement proofs between
layers that an expert establishes manually~\cite{Ma-al:ATC22}.
We combine these two~ideas to let an LLM agent perform rewrites and prove
in \lean that each rewrite is a sound refinement step~\cite{AbadiL91}.
Each rewrite has a fixed kind, \eg, adding a \emph{ghost} field or deleting a
field, and a \lean tactic for that kind generates its refinement obligations,
proving most of them automatically.
We compose the steps' soundness into a single refinement theorem,
so that every safety property proved for the abstract version provably holds for the
original protocol.
\autoref{fig:abstraction} illustrates our stepwise rewrites on our running example to obtain a
more abstract, easier-to-prove protocol.

\paragraph{From the network to a history.}
Following prior work~\cite{AbadiL91,Padon-al:OOPSLA17}, we replace the network with a
monotonically increasing history variable.
The rewrite takes the following five steps.
\begin{enumerate}
\item \emph{Adding a ghost field.}
  A ghost relation \code{voted v c t} records every vote cast and is never
  reset (\absstep{1}~in \autoref{fig:abstraction}): it is set when a node votes
  in \code{grant}, and when a candidate votes for itself in \code{timeout}.
  No guard or other field reads it, so comparing the two~versions
  syntactically proves the step.
\item \emph{Deleting a guard.}
  The guard \code{request c t |$\in$| network} of the action \code{grant}
  improves readability, but is not needed for the safety property, so we
  delete it (\absstep{2}~in \autoref{fig:abstraction}).
  Deleting a guard is always a sound refinement step, as it only adds
  executions: each step of the old version is one of the new.
\item \emph{Proving coupling invariants.}
  As usual in data refinement~\cite{HeHS86}, \emph{coupling invariants}
  relate the old fields to the new one.
  Here, every vote in the network or in \code{votesGranted} is
  recorded in \code{voted} (\code{vote_cast} and \code{vote_counted},
  \absstep{3}~in \autoref{fig:abstraction}).
  They are clearly inductive: a vote is recorded when sent, before being
  counted.
\item \emph{Changing an action.}
  The action \code{becomeLeader} no longer requires
  \code{2 * |$\lvert$|votesGranted c|$\rvert$| > |$\lvert$|all|$\rvert$|}, but (\absstep{4}~in \autoref{fig:abstraction})
  \code{2 * |$\lvert$|{v |$\mid$| voted v c (term c)}|$\rvert$| > |$\lvert$|all|$\rvert$|}.
  However, this guard is intermediate, as a later rewrite, \absstep{6}, abstracts it once more.
  By \code{vote_counted}, this intermediate guard is weaker than the old one, which
  establishes the refinement.
\item \emph{Deleting fields.}
  After the previous step, \code{votesGranted} becomes dead state.
  Apart from updating itself, it was read only by the guard of
  \code{becomeLeader}, which the previous step replaced.
  The network becomes dead state as well: since step~2, it is read only by
  the actions that move messages (\code{collect}, \code{drop}, and
  \code{duplicate}), which update nothing but these two fields.
  We can therefore safely delete both (\absstep{5}~in
  \autoref{fig:abstraction}), and the
  actions that move messages become stuttering steps.
  A tactic that we define once for this kind of step proves refinement fully automatically.
\end{enumerate}
These five steps remove the network altogether, and the remaining protocol can still be simplified further.

\paragraph{From majorities to quorums.}
The remaining protocol still counts votes, and SMT solvers are inefficient at
reasoning about set cardinalities.
Following Padon \etal~\cite{Padon-al:OOPSLA17}, we abstract majorities into
quorums (\absstep{6}~in \autoref{fig:abstraction}).
We add a type \code{quorum} with a single axiom, \code{quorum_intersection},
which states that any two quorums share a node.
The guard of \code{becomeLeader} then asks for a quorum whose members all
voted for \code{c}.
The previous protocol is an instance thereof, which instantiates
\code{quorum} with the type of sets having strictly more than half of the nodes (\code{{S : Finset node // 2 * |$\lvert$|S|$\rvert$| > |$\lvert$|all|$\rvert$|}}),
and \code{member} with set membership.
Establishing refinement amounts to proving \code{quorum_intersection} for this instance,
which is straightforward in \lean by applying a single lemma from \mathlib~\cite{mathlib20}.

\begin{figure}[t]
\begin{subfigure}{\columnwidth}
\begin{leancode}
invariant [leader_majority]
  role c = leader |$\to$| 2 * |$\lvert$|votesGranted c|$\rvert$| > |$\lvert$|all|$\rvert$|
invariant [sent_voter]  vote v c t |$\in$| network |$\to$|
  t |$\le$| term v |$\land$| (t = term v |$\to$| votedFor v = some c)
invariant [counted_voter]
  role c |$\neq$| follower |$\land$| v |$\in$| votesGranted c |$\to$|
  term c |$\le$| term v |$\land$| (term c = term v |$\to$| votedFor v = some c)
invariant [sent_unique]
  vote v c1 t |$\in$| network |$\land$| vote v c2 t |$\in$| network |$\to$| c1 = c2
invariant [counted_unique]
  role c1 |$\neq$| follower |$\land$| role c2 |$\neq$| follower |$\land$| term c1 = term c2
  |$\land$| v |$\in$| votesGranted c1 |$\land$| v |$\in$| votesGranted c2 |$\to$| c1 = c2
invariant [sent_counted_unique]
  vote v c t |$\in$| network |$\land$| role c' |$\neq$| follower |$\land$| term c' = t
  |$\land$| v |$\in$| votesGranted c' |$\to$| c = c'
\end{leancode}
\caption{For the protocol of \autoref{fig:election}.}
\label{fig:inv-concrete}
\end{subfigure}
\par\vspace{8pt}
\begin{subfigure}{\columnwidth}
\begin{leancode}
invariant [voted_voter]  voted v c t |$\to$|
  t |$\le$| term v |$\land$| (t = term v |$\to$| votedFor v = some c)
invariant [voted_unique]
  voted v c1 t |$\land$| voted v c2 t |$\to$| c1 = c2
invariant [leader_quorum]
  role c = leader |$\to$| |$\exists$| q, |$\forall$| v, member q v |$\to$| voted v c (term c)
\end{leancode}
\caption{For the abstract protocol of \autoref{fig:abstraction}.}
\label{fig:inv-abstract}
\end{subfigure}
\caption{Inductive invariants that imply \code{election_safety}.}
\label{fig:invariants}
\vspace{-2pt}%
\end{figure}

\paragraph{Completing the round-trip.}
The resulting protocol is much simpler, and its invariant has only three
instead of the original six~clauses, as shown in \autoref{fig:invariants}.
By composing the per-rewrite refinements into a single refinement theorem,
we prove that the original protocol refines the resulting one.
Thus, we prove \code{election_safety} for the latter, and our refinement
theorem guarantees that it holds for the original protocol as well.

\subsection{Agentic Inference with Fast Feedback}
\label{sec:ov-harness}

We have now abstracted the protocol (\autoref{fig:abstraction}), but its
inductive invariant (\autoref{fig:inv-abstract}) still has to be inferred.
Invariant inference is a hard problem even for protocols in EPR, where the best
automated tools need hours for Paxos and fail on some of its
variants~\cite{Ma-al:SOSP19,Koenig-al:PLDI20,Hance-al:NSDI21,YaoTGN22}.
We leave this search to an LLM agent, which usually tries and revises a
candidate invariant iteratively.
Thus, we require a verifier that makes each attempt cheap and provides
informative feedback to the agent, which we achieve with the following
techniques.

\begin{figure*}[t]
\centering
\input{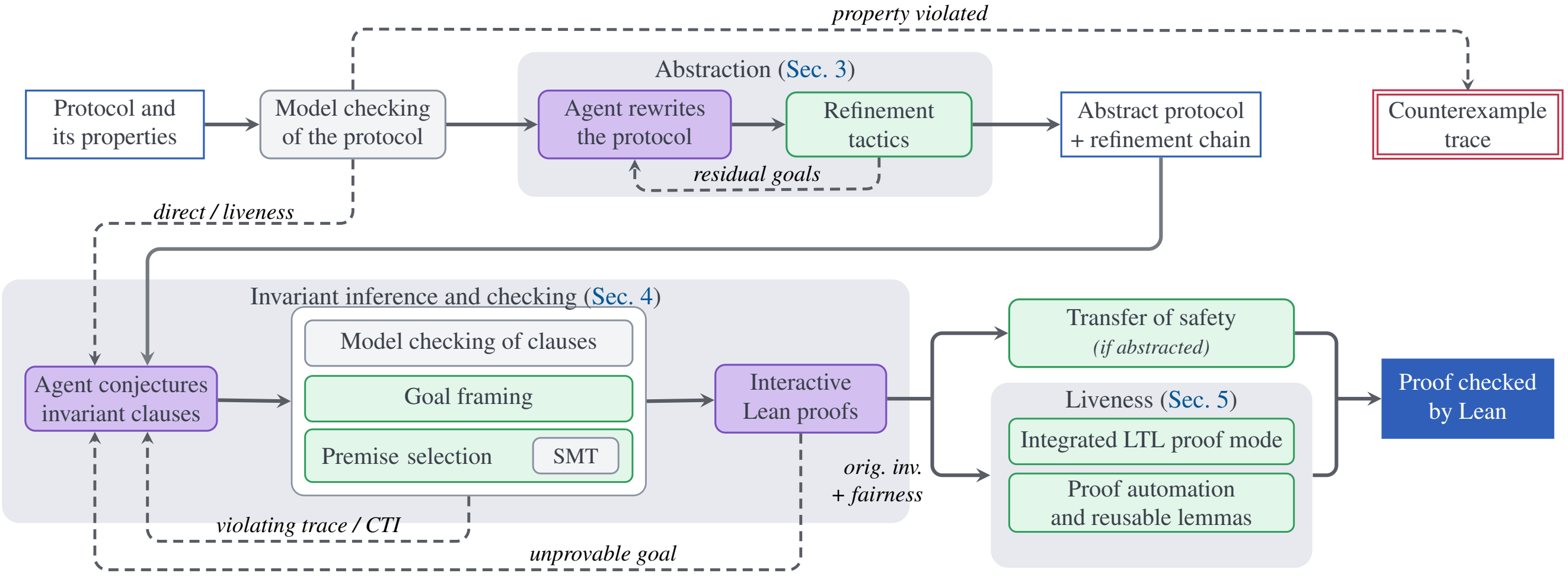}
\resizebox{0.98\textwidth}{!}{%
\begin{tikzpicture}[font={\fontsize{9.6}{11.5}\selectfont}, >=stealth, x=0.88cm]

  \def\ra{0}
  \node[pipeline/artifact, minimum width=25mm] (in) at (0,\ra)
    {Protocol and\\ its properties};
  \node[pipeline/existing, minimum width=26mm] (val) at (3.8,\ra)
    {Model checking\\ of the protocol};
  \node[pipeline/llmstep, minimum width=27mm] (rw) at (8.3,\ra)
    {Agent rewrites\\ the protocol};
  \node[pipeline/step, minimum width=26mm] (sim) at (12.2,\ra)
    {Refinement\\ tactics};
  \node[pipeline/artifact, minimum width=28mm] (abs) at (16.7,\ra)
    {Abstract protocol\\ + refinement chain};
  \node[pipeline/outcome, minimum width=26mm] (cex) at (21.6,\ra)
    {Counterexample\\ trace};

  \begin{scope}[on background layer]
    \node[pipeline/panel, fit=(rw) (sim), inner xsep=8pt, inner ysep=15pt] (pabs) {};
  \end{scope}
  \node[pipeline/title, anchor=north]
    at ($(pabs.north)+(0,-0.04)$) {Abstraction (\autoref{sec:abstraction})};

  \draw[pipeline/flow] (in) -- (val);
  \draw[pipeline/flow] (val) -- (rw);
  \draw[pipeline/flow] (rw) -- (sim);
  \draw[pipeline/flow] (sim) -- (abs);
  \draw[pipeline/revise, rounded corners=5pt]
    (sim.south) -- ++(0,-0.44)
    -- node[pipeline/label, midway, above, inner sep=1pt] {residual goals}
       ($(rw.south)+(0,-0.44)$) -- (rw.south);
  \draw[pipeline/revise, rounded corners=5pt]
    (val.north) -- ++(0,0.85)
    -- node[pipeline/label, midway, above, inner sep=1.5pt] {property violated}
       ($(cex.north)+(0,0.85)$) -- (cex.north);

  \def\rb{-3.85}
  \node[pipeline/llmstep, minimum width=26mm] (conj) at (0.1,\rb)
    {Agent conjectures\\ invariant clauses};

  \node[pipeline/subexist, minimum width=46mm] (chkMC) at (5.65,\rb+0.78)
    {Model checking of clauses};
  \node[pipeline/subext, minimum width=46mm] (chkFrm) at (5.65,\rb)
    {Goal framing};
  \node[pipeline/subext, minimum width=46mm, minimum height=7.4mm, align=left, text width=42mm] (chkPrem) at (5.65,\rb-0.80)
    {\hspace{1pt}Premise selection};
  \node[pipeline/subexist, minimum width=12mm, minimum height=5.0mm, inner sep=1.5pt, font={\fontsize{8.8}{10}\selectfont}]
    (chkSMT) at ($(chkPrem.east)+(-0.92,0)$) {SMT};

  \node[pipeline/llmstep, minimum width=24mm] (itp) at (10.95,\rb)
    {Interactive\\ \lean proofs};

  \node[pipeline/step, minimum width=40mm, minimum height=9.5mm] (tr) at (16.55,\rb+0.92)
    {Transfer of safety\\{\fontsize{8.2}{9.5}\selectfont\itshape (if abstracted)}};

  \node[pipeline/subext, minimum width=40mm] (livMode) at (16.55,\rb-0.60)
    {Integrated LTL proof mode};
  \node[pipeline/subext, minimum width=40mm] (livAuto) at (16.55,\rb-1.46)
    {Proof automation\\and reusable lemmas};

  \begin{scope}[on background layer]
    \node[pipeline/panel, fit=(conj) (chkMC) (chkPrem) (itp), inner xsep=9pt, inner ysep=16pt] (pinf) {};
    \node[pipeline/group, fit=(chkMC) (chkFrm) (chkPrem), inner xsep=5pt, inner ysep=5pt] (chkBox) {};
    \node[pipeline/panel, fit=(livMode) (livAuto), inner xsep=7pt, inner ysep=14pt] (pliv) {};
  \end{scope}
  \node[pipeline/title, anchor=north]
    at ($(pinf.north)+(0,-0.04)$) {Invariant inference and checking (\autoref{sec:harness})};
  \node[pipeline/title, anchor=north]
    at ($(pliv.north)+(0,-0.04)$) {Liveness (\autoref{sec:temporal})};

  \node[pipeline/result, minimum width=24mm, minimum height=11mm] (out) at (21.6,\rb)
    {Proof checked\\ by \lean};

  \draw[pipeline/flow] (conj) -- (chkBox.west);
  \draw[pipeline/flow] (chkBox.east) -- (itp);

  \coordinate (branchL) at ($(itp.east)+(0.72,0)$);
  \draw[line width=1.45pt, draw=pipeInk!85] (itp.east) -- (branchL);
  \draw[pipeline/flow, rounded corners=4pt] (branchL) |- (tr.west);
  \draw[pipeline/flow, rounded corners=4pt] (branchL) |- (pliv.west);
  \node[pipeline/label, left, align=right] at ($(branchL)+(-0.08,-1.18)$) {orig.\ inv.\\+ fairness};

  \coordinate (branchR) at ($(out.west)+(-0.72,0)$);
  \draw[line width=1.45pt, draw=pipeInk!85, rounded corners=4pt] (tr.east) -| (branchR);
  \draw[line width=1.45pt, draw=pipeInk!85, rounded corners=4pt] (pliv.east) -| (branchR);
  \draw[pipeline/flow] (branchR) -- (out.west);

  \coordinate (f1y) at ($(pinf.south)+(0,-0.25)$);
  \coordinate (f2y) at ($(pinf.south)+(0,-0.65)$);
  \coordinate (conjB1) at ($(conj.south)+(0.42,0)$);
  \coordinate (conjB2) at ($(conj.south)+(-0.42,0)$);
  \draw[pipeline/revise, rounded corners=5pt]
    (chkBox.south) -- (chkBox.south |- f1y)
    -- node[pipeline/label, midway, above, inner sep=1.2pt] {violating trace / CTI}
       (conjB1 |- f1y) -- (conjB1);
  \draw[pipeline/revise, rounded corners=5pt]
    (itp.south) -- (itp.south |- f2y)
    -- node[pipeline/label, pos=0.28, above, inner sep=1.2pt] {unprovable goal}
       (conjB2 |- f2y) -- (conjB2);

  \coordinate (conjT1) at ($(conj.north)+(0.42,0)$);
  \coordinate (conjT2) at ($(conj.north)+(-0.42,0)$);
  \coordinate (midAbs) at ($(pinf.north)+(0,0.42)$);
  \draw[pipeline/link, rounded corners=5pt]
    (abs.south) -- (abs.south |- midAbs) -- (conjT1 |- midAbs) -- (conjT1);
  \coordinate (midSkip) at ($(pinf.north)+(0,0.78)$);
  \draw[pipeline/revise, rounded corners=5pt]
    (val.south) -- (val.south |- midSkip)
    -- node[pipeline/label, midway, above, inner sep=1.2pt] {direct / liveness}
       (conjT2 |- midSkip) -- (conjT2);

\end{tikzpicture}%
}
\vspace{4pt}
\caption{The pipeline: agent steps~(\pipeswatch{pipeline/llmstep}), existing \veil~(\pipeswatch{pipeline/existing}), our extensions~(\pipeswatch{pipeline/step}), and artefacts~(\pipeartswatch). Dashed arrows carry bypasses or feedback; the agent iterates until it proves the property, finds a violation, or times out.}
\label{fig:pipeline}
\vspace{-2pt}%
\end{figure*}

\paragraph{Ordering checks by cost.}
\looseness=-1
Since \veil~\cite{VeilPaper} is a multi-modal verifier, the
agent can validate a candidate invariant using increasingly expensive modes (\autoref{fig:pipeline}).
First, we model-check candidate invariants on a finite
instance~\cite{Lace26}.
This quickly filters out wrong invariants, but cannot tell whether an
invariant is inductive.
Second, we check every verification condition~\cite{LoomPOPL26} with the SMT
solver~\cite{mohamed2025leansmtsmttacticdischarging}.
If the solver refutes a verification condition, it returns a counterexample
to induction (CTI), which becomes the agent's feedback for the next iteration.
Finally, when the solver can neither prove nor refute a verification condition,
we fall back to an interactive proof in \lean for just this condition, which
is handed to the agent.

\paragraph{Premise selection and goal framing.}
For large protocols, the invariant can have hundreds of clauses, and with all
of them as premises, the SMT solver fails even on simple goals.
We therefore have the agent assign each clause to a group, \eg, election or log
replication in Raft, and the solver first tries a goal with only the clauses of
its group as premises (\autoref{sec:harness-premises}).
Moreover, many clauses depend only on state that a given action does not
modify.
We call a goal for such a clause a \emph{frame goal}, and we have implemented
a \lean tactic that discharges frame goals without calling the solver
(\autoref{sec:harness-framing}).

\paragraph{Abstract and concrete types.}
SMT solvers work better with abstract types, while interactive proofs benefit
from concrete ones and their lemmas in \mathlib~\cite{mathlib20}.
We thus declare a protocol's data types via \emph{type
classes}~\cite{WadlerB89}: a class declares the operations of a type and the
laws they obey.
The solver sees uninterpreted operations constrained by these laws, while
interactive proofs use a concrete instance (\autoref{sec:harness-classes}).

\paragraph{The agent and its harness.}
A \emph{main agent} drives the pipeline through the MCP tools of our
\emph{harness}.
It edits the protocol and the invariant, and calls a tool to take an
abstraction step or to run a check; the tool returns only a violating trace,
a CTI, or the residual goals.
To keep proofs out of its context, it delegates interactive proofs to
\emph{prover subagents} of two tiers, a cheaper and a stronger model.

\subsection{Putting It All Together}
\label{sec:ov-all}

\looseness=-1
\autoref{fig:pipeline} shows the full pipeline, pairing an LLM agent with \veil.
\veil provides the specification language, model checker~\cite{Lace26}, and SMT
backend~\cite{VeilPaper}; we extend it with protocol refinement, goal framing,
and premise selection to handle larger protocols, as well as support for
liveness proofs.
The protocol is first model-checked, so that a violated property yields a
counterexample before any proof is attempted.
In the \emph{abstraction} stage, the agent attempts to simplify the protocol;
our refinement tactics prove each rewrite and compose them into a refinement
chain~(\autoref{sec:abstraction}).
Next, in the \emph{inference} stage, the agent conjectures invariants,
validates them cheaply with \veil's model checker when possible, and proves
inductiveness with goal framing and premise selection over
SMT~(\autoref{sec:harness}), falling back to interactive \lean proofs for
remaining goals.
After abstraction, the refinement chain transfers safety back to the original
protocol, yielding a single proof checked by \lean.

For liveness, the pipeline skips the abstraction stage, since our simplified
refinement, unlike that of Abadi and Lamport~\cite{AbadiL91}, does not
necessarily preserve liveness properties.
Instead, it runs the same inference stage directly on the original protocol,
and the agent proves liveness from the inferred invariant and fairness
assumptions using the newly integrated temporal proof mode and
automation~(\autoref{sec:temporal}).

\vspace{-10pt}

\section{The Abstraction Round-Trip}
\label{sec:abstraction}

In this section, we outline the abstraction process of \autoref{sec:ov-abstraction}.

\subsection{Soundness via Forward Simulation}
\label{sec:abs-fsim}

\looseness=-1
Each rewrite must preserve the desired safety property.
We guarantee this with a \emph{forward simulation}~\cite{LynchV95}: a relation
$R$ between the states of a protocol $C$ and of a more abstract protocol $A$
that relates every initial state of $C$ to some initial state of $A$, and
matches each step of $C$ either by a step of $A$ or by a stuttering step of
$A$~\cite{AbadiL91}:
\[
  R(c, a) \land c \to_C c' \;\Rightarrow\;
  \exists a'.\; R(c', a') \land (a \to_A a' \lor a' = a).
\]
By induction on executions, every reachable state $c$ of $C$ is related by $R$
to a reachable state $a$ of $A$~\cite{LynchV95,Lynch96}.
Hence, if a safety property $P_A(a)$ implies $P_C(c)$ whenever $R(c, a)$ holds,
then proving $P_A$ for $A$ establishes $P_C$ for $C$ as well.

After establishing a forward simulation for each rewrite, we obtain a forward
simulation from the original protocol to the final protocol by transitivity.
If $R_1$ is a forward simulation from $C$ to $B$ and $R_2$ is one from $B$
to $A$, then their composition
\[
  (R_1 \circ R_2)(c, a) \;\Leftrightarrow\; \exists b.\; R_1(c, b) \land R_2(b, a)
\]
is a forward simulation from $C$ to $A$.
Thus, each step relates only two consecutive versions that differ by one~rewrite.

\subsection{Rewriting Steps and Their Proofs}
\label{sec:abs-steps}

Proving a simulation by hand is laborious.
Hence, we restrict rewrites to the five kinds used in
\autoref{sec:ov-abstraction}: adding a ghost field (step~1), proving a
coupling invariant (step~3), changing an action (steps~2 and~4), deleting
fields (step~5), and abstracting a type (step~6).
Each kind limits what a rewrite may change, so our kind-specific \lean tactics can
generate its simulation proof obligations and discharge most of them automatically.

\paragraph{Adding a ghost field.}
This rewrite adds a ghost field that stores data that is useful for reasoning purposes
but that the protocol does not need for execution,
such as the history of votes (\code{voted} in \autoref{fig:abstraction}).
We define the simulation relation~$R(c, a)$ to hold iff $c$ is equal to $a$
after erasing the ghost field in $a$.
A properly used ghost field influences neither control flow nor state updates of the
concrete protocol~$C$~\cite{OwickiG76,AbadiL91}.
Thus, we can match each branch of every action of $C$ with the same branch in $A$.
Our tactic automatically proves this simulation by a case analysis on
the branches, and fails if a ghost field is misused.

\paragraph{Proving coupling invariants.}
A coupling invariant~$J$ relates fields within a single protocol,
such as \code{vote_counted} in \autoref{fig:abstraction}.
This invariant is added to the protocol with the state and actions unchanged.
We prove a coupling invariant inductively like any other invariant.
Since a coupling invariant usually reads only a few fields,
our frame tactic (\autoref{sec:ov-harness}) turns out to be especially useful here,
as it discharges the proof obligations for this invariant for many actions without
calling the SMT solver, leaving only a few proof obligations for the solver or,
failing that, for the agent to prove interactively.

\paragraph{Changing an action.}
This rewrite typically rewrites an action locally, \eg, by deleting a guard, by
changing a guard with the help of a coupling invariant, or by relaxing the
condition of a nondeterministic choice.
Two~states are related iff they are equal \emph{and} the coupling invariants hold.
For \code{becomeLeader} (\absstep{4}~in \autoref{fig:abstraction}), $R(c, a)$ holds iff
$a = c$ and $c$ satisfies both \code{vote_cast} and \code{vote_counted}.
Under \code{vote_counted}, the old guard implies the new one, and
\code{vote_cast} is needed for \code{collect} to preserve \code{vote_counted}.
\lean's metaprogramming lets our tactic identify such local rewrites and
reduce the simulation to implications between the old and the new
conditions, which the SMT solver usually discharges automatically, as our
harness discourages complex rewrites.

\paragraph{Deleting fields.}
This rewrite deletes fields that are no longer used, \ie,
not read by any guard, state update, or invariant,
such as \code{votesGranted} and the network in \autoref{fig:abstraction}.
More precisely, it deletes a field definition, all its write operations, and
actions without any state updates left.
We define the simulation relation~$R(c, a)$ to hold iff $c$ is equal to $a$
after erasing the deleted fields in $c$.
Actions in protocol~$C$ that this rewrite deletes
are matched with stuttering steps.
Our tactic automatically proves refinement if there are no uses of the deleted
fields in $C$.
Otherwise, the fields cannot be deleted, and the tactic fails.

\paragraph{Abstracting a type.}
This rewrite replaces a concrete type and its operations by an abstract type
class, which hides their implementation from the SMT solver behind
uninterpreted operations and the axioms relevant to the proof.
The agent applies it to protocol-specific types, such as \code{quorum} in our
running example (\absstep{6}~in \autoref{fig:abstraction}), in the same way as
standard data types are declared via type classes
(\autoref{sec:ov-harness}), but with a class of its own.
Instantiating this class produces proof obligations that the concrete type and
its operations satisfy all axioms of the type class.
\lean then guarantees that every property proved with the class also holds
for the concrete instance, which establishes the refinement.

\subsection{When to Abstract}
\label{sec:abs-when}

An unsuitable abstraction rewrite only adds cost: each step takes time and tokens, and a
useless ghost variable adds verification conditions.
Before rewriting, the agent therefore drafts part of the invariant and checks
the original protocol with the SMT solver, to see where the solver struggles.
It then follows the order of \autoref{sec:ov-abstraction}: ghost field,
coupling invariant, action changes, deletion.
It also consults a catalogue of rewrites from prior work, such as history
variables~\cite{AbadiL91}, total orders for compared
integers~\cite{TaubeLMPSSWW18}, and quorums for majorities~\cite{Padon-al:OOPSLA17}.
Our catalogue contains only local rewrites to achieve a higher degree of automation
for discharging the corresponding proof obligations, and excludes, \eg, a reduction~\cite{Lipton75};
but users of our framework can add such rewrites and tactics.

\vspace{-6pt}
\section{Scaling Invariant Checking}
\label{sec:harness}

On a large protocol, an invariant of hundreds of clauses yields thousands of
verification conditions per iteration.
This section describes how we take most of this routine work off the agent.

\subsection{Premise Selection}
\label{sec:harness-premises}

With hundreds of clauses as premises, the solver often fails even on simple
goals (\autoref{sec:ov-harness}).
We therefore have the agent register each clause in one or more groups, which
usually follow the components of the protocol.
The solver first tries a goal with only the clauses in the groups of its
target.
A counterexample found with selected premises may violate other clauses, so
the agent inspects it and can rerun the check with all clauses as premises.
For every proved goal, the harness records the selected premises in a table
that serves as a cache: a goal is checked again only when its clause, its
action, or one of its premises changes.
The final check replays the table, with a generated \lean lemma that the
selected premises follow from the invariant, so the table cannot be forged.

\subsection{Goal Framing}
\label{sec:harness-framing}

Over 40\% of all goals in our benchmarks are \emph{frame goals}
(\autoref{sec:rq4}): the action does not modify any state that the clause
reads.
We prove them with a dedicated \lean tactic, which is an order of magnitude
faster than the solver.
The tactic unfolds the action's weakest precondition into a tree of guards,
choices, and branches, and traverses every path of it, building the proof term
without any search.
On each path, it checks that the action leaves the fields read by the clause
unchanged, and closes the goal with the clause in the pre-state.

\subsection{Type Class Encoding}
\label{sec:harness-classes}

Our encoding keeps a type abstract for the solver and concrete for
interactive proofs (\autoref{sec:ov-harness}).
The harness instructs the agent to recognise data types that are instances of
our classes; the agent can add protocol-specific ones
(\autoref{sec:abs-steps}).

We provide a library of type classes for data structures common in protocol
specifications (sequences, finite sets, finite maps, bags), each with a
companion class of laws, and register \lean's data structures, such as
\code{List} and \code{Finset}, as their lawful instances.
For sequences, which often model logs:
\begin{leancode}
class TSeq (|$\alpha$| |$\sigma$| : Type) where
  empty  : |$\sigma$|
  len    : |$\sigma$| |$\to$| Int
  nth    : |$\sigma$| |$\to$| Int |$\to$| |$\alpha$|
  append : |$\sigma$| |$\to$| |$\alpha$| |$\to$| |$\sigma$|
  -- concat, subSeq, and the other operations
class LawfulTSeq (|$\alpha$| |$\sigma$| : Type) [TSeq |$\alpha$| |$\sigma$|] where |\label{line:tslawclass}|
  len_append : |$\forall$| (s : |$\sigma$|) e, len (append s e) = len s + 1
  -- further laws, e.g., for nth and concat
instance : TSeq |$\alpha$| (List |$\alpha$|) where |\label{line:tslist}|
  len l := l.length
  append l e := l ++ [e]
  -- the other operations, on lists
instance listLawful : LawfulTSeq |$\alpha$| (List |$\alpha$|) where |\label{line:tslawful}|
  len_append l e := by simp
  -- proofs of the other laws
\end{leancode}
The class \code{LawfulTSeq} (line~\ref{line:tslawclass}) collects the laws of
\tla-style sequences, and lines~\ref{line:tslist}--\ref{line:tslawful} register
\code{List} as an instance that satisfies them.
A specification declares its type of logs:
\begin{leancode*}{linenos=false}
type logSeq [TSeq logEntry logSeq] [LawfulTSeq logEntry logSeq]
prove_on_instantiation { logSeq := List logEntry }
\end{leancode*}
The first line declares \code{logSeq} as an abstract type with the
operations of \code{TSeq} and their laws.
A goal proved by the solver is parametric in \code{logSeq}, so the solver sees
only uninterpreted symbols, with the laws as hypotheses.
The harness then instantiates such theorems with the type the protocol uses,
\code{List logEntry} (the second line), whose instances
\lean finds in our library.
A goal proved interactively is stated directly on \code{List logEntry}, so the agent
can use \mathlib's lemmas about lists.

\vspace{-6pt}
\section{Proving Temporal Properties in \veil}
\label{sec:temporal}

To prove liveness, we integrate our \lean library for LTL,
Lentil~\cite{Lentil}, into \veil, adding automation for goals about one
state or transition and commands to reuse temporal lemmas.

\subsection{Specifying Temporal Properties}
\label{sec:temporal-spec}

As a running example, we consider a liveness property of the FLASH cache
coherence protocol~\cite{KuskinOHHSGCNBHGRH94} from
\tlapsbench~\cite{TLAPSBench}. 
\autoref{fig:flash-temporal} shows how we specify and prove it.
The field \code{shwbCmd} records which message occupies the shared-writeback
channel, with \code{SHWB_None} indicating an empty channel.
Whenever the channel holds a message, it should eventually become empty.
We extend \veil with the \code{veil_temporal_def} command, which we use
here to define \code{drains}, the temporal formula for this property
(lines~\ref{line:flash_drains_begin}--\ref{line:flash_drains_end}).
In the LTL library's notation, the brackets $\ulcorner\,\cdot\,\urcorner$
lift a predicate on the protocol state to a temporal formula, and
$\leadsto$ is the \emph{leads-to} operator.
The formula $P \leadsto Q$ means that whenever $P$ holds, $Q$ holds at that point or later.

\begin{figure}[t]
\difftight
\begin{leancode*}{firstnumber=1,numbersep=5pt,xleftmargin=13pt}
veil_temporal_def drains := |\label{line:flash_drains_begin}|
  |$\ulcorner$| shwbCmd |$\ne$| SHWB_None |$\urcorner$| |$\leadsto$| |$\ulcorner$| shwbCmd = SHWB_None |$\urcorner$| |\label{line:flash_drains_end}|

temporal [ShWbProgress] Fairness |$\to$| drains |\label{line:flash_property}|

veil_temporal_lemma drain : |\label{line:flash_drain_lemma}|
    (|$\Box$| |$\langle$|NextStep|$\rangle$| |$\land$| |$\mathcal{WF}$| (NI_FAck |$\lor$| NI_ShWb))
      |\codebar|-tl- (drains) := by
  tstart hNext hFair |\label{line:flash_tstart}|
  trevert hNext hFair ; tapply wf1_original' |\label{line:flash_wf1}|
  tsplit_ands <;> tmonotone <;> unveil_temporal
  all_goals (/- math automation elided -/ ; grind) |\label{line:flash_grind}|

prove_temporal_by [ShWbProgress] |\label{line:flash_prove}|
  tintro hFair ; tunfold Fairness at hFair
  trcases hFair with |$\langle$|-, -, -, h|$\rangle$|
  thave_veil_temporal_lemma done := drain |$\langle$|hNext, h|$\rangle$|
  tapply done
\end{leancode*}
\vspace{4pt}
\caption{A liveness property of FLASH and its proof.}
\label{fig:flash-temporal}
\end{figure}

The \code{temporal} declaration (line~\ref{line:flash_property}) then
introduces \code{ShWbProgress} as the property we want to prove,
which states that \code{drains} holds on every FLASH execution satisfying
the protocol's fairness assumptions, abbreviated as \code{Fairness}.

\subsection{The Temporal Proof Mode}
\label{sec:temporal-mode}

To prove \code{ShWbProgress}, we first establish \code{drains} from the
protocol's step relation and one conjunct of \code{Fairness}: weak
fairness~\cite{Lamport94} of the two actions that clear the channel.
The command \code{veil_temporal_lemma} (line~\ref{line:flash_drain_lemma})
states and proves this as the lemma \code{drain}, a temporal sequent
\code{P |\codebar|-tl- Q}: every execution satisfying $P$ also satisfies $Q$.
Its first premise, $\Box\langle\texttt{NextStep}\rangle$, says that every two
consecutive states satisfy the protocol's step relation; the second is the
fairness assumption, where $\mathcal{WF}$ denotes weak
fairness.
The tactic \code{tstart} (line~\ref{line:flash_tstart}) names the two
premises, leaving us with the goal
\begin{leancodex}
hNext : |$\Box$| |$\langle$|NextStep|$\rangle$|
hFair : |$\mathcal{WF}$| (NI_FAck |$\lor$| NI_ShWb)
|\codebar|-tl- |$\ulcorner$| shwbCmd |$\ne$| SHWB_None |$\urcorner$| |$\leadsto$| |$\ulcorner$| shwbCmd = SHWB_None |$\urcorner$|
\end{leancodex}
It resembles an ordinary \lean proof state, with temporal hypotheses and a
temporal conclusion, and the proof mode provides temporal counterparts of
familiar \lean tactics.
At line~\ref{line:flash_wf1}, \code{trevert} moves both hypotheses back into
the conclusion, and \code{tapply} applies \code{wf1_original'}, Lamport's
rule WF1~\cite{Lamport94}, which leaves a conjunction of three obligations.

\subsection{Discharging State and Transition Goals}
\label{sec:temporal-goals}

The tactic \code{tsplit_ands} splits this conjunction into three goals of the
form $R \Rightarrow S$, \ie, $\Box(R \to S)$.
With $P$ and $Q$ the two sides of $\leadsto$ in \code{drains}, the first is
\begin{leancodex}
|\codebar|-tl- (P |$\land$| |$\langle$|NextStep|$\rangle$|) |$\Rightarrow$| |$\bigcirc$| (P |$\lor$| Q)
\end{leancodex}
where $\bigcirc$ refers to the next state.
The tactic \code{tmonotone} strips the outer $\Box$, by its monotonicity, so
that the goal concerns a single transition.
Our tactic \code{unveil_temporal} then introduces the two states of that
transition and simplifies the \veil-specific constructs.
The first-order goal that remains is discharged by \lean's
\code{grind}~\cite{MorrisonM26} (line~\ref{line:flash_grind}) or by
\code{veil_solve_temporal}, which calls \veil's SMT solver.
The second goal is similar, and the third, $P \Rightarrow \mathsf{Enabled}\ A$
for an action $A$, concerns a single state, as $\mathsf{Enabled}\ A$ holds
iff the state has an $A$-successor.

\subsection{Proving and Reusing Temporal Lemmas}
\label{sec:temporal-lemmas}

The command \code{veil_temporal_lemma} makes \code{drain} available by name to
later proofs; a lemma can also be declared first and proved later, with
\code{prove_veil_temporal_lemma}.
We reuse \code{drain} to prove \code{ShWbProgress}.
The command \code{prove_temporal_by} (line~\ref{line:flash_prove}) opens a
tactic proof of
\begin{leancodex}
|$\ulcorner$|Init|$\urcorner$| |$\land$| |$\Box\langle$|NextStep|$\rangle$| |$\land$| |$\Box\ulcorner$|Invariants|$\urcorner$| |\codebar|-tl- ShWbProgress
\end{leancodex}
and names its three premises.
We introduce \code{hFair}, extract with \code{trcases} the fairness conjunct
that \code{drain} needs, and obtain \code{done : drains} with
\code{thave_veil_temporal_lemma}, and \code{done} closes the goal.
Larger temporal proofs are structured in the same way, with intermediate
steps as separate lemmas.

\vspace{-7pt}

\section{Implementation and Evaluation}
\label{sec:evaluation}

We built the harness, tactics, and benchmark ports with coding agents; the
designs of Secs.~\ref{sec:abstraction}--\ref{sec:temporal} are ours.\footnote{Our
implementation is available at \url{https://verse-lab.org/InVeil}.}
Our evaluation aims to answer the following research questions:
\begin{itemize}
\item \textbf{RQ1}: How many verification tasks does our pipeline prove,
  and at what cost, compared to the state-of-the-art agentic harness for the
  \tla Proof System (\tlaps)~\cite{CousineauDLMRV12}?
\item \textbf{RQ2}: Is proving in \veil cheaper than in \tlaps?
\item \textbf{RQ3}: Does the abstraction round-trip make invariant inference cheaper,
  and for which protocols?
\item \textbf{RQ4}: How much do premise selection and goal framing contribute to the
  efficiency of SMT-based reasoning?
\item \textbf{RQ5}: How much do the proof mode and the theorems of our LTL
  library contribute to the efficiency of liveness proofs?
\end{itemize}

\subsection{Experimental Setup}
\label{sec:eval-setup}

\paragraph{Benchmarks.}
We evaluate on \tlapsbench~\cite{TLAPSBench}, which at the time of writing has
94 accessible specifications with 264 \emph{proof targets}, \ie, the
theorems to be proved about them.\footnote{Commit \texttt{056dc50} of
\url{https://github.com/specular-org/tlaps-bench}.}
They comprise 83 regular specifications, 9 harder ones,
on which frontier agents struggle or spend a lot, and 2 even harder ones under development, CCF Raft~\cite{HowardKACC25} and the
PirateShip consensus protocol~\cite{MishraGTGCHJ26}.
A specification counts as proved only if all of its targets are proved.
RQ1 uses the whole benchmark, while the ablation experiments use subsets of
it.

\paragraph{From \tla to \veil.}
The benchmark is written in \tla, so we use an LLM agent to translate each
specification into \veil.
To check that a translation is faithful, we model-check the \tla specification
with \tlc~\cite{YuML99} and its translation with \veil~\cite{Lace26} on the same
finite instance, starting from the initial states, and compare the number of
distinct states at every depth of the search.
For actions that this search does not reach, the agent audits the translation
against the source.

\paragraph{Baseline and configuration.}
\looseness=-1
We compare against the official \tlapsbench harness~\cite{TLAPSBench}, the
standard setup for agent-driven protocol verification.
All experiments run on an AWS EC2 r8i.4xlarge instance with
128\,GiB of memory, and every run has a time limit of twelve~hours.
Our main agent is Claude Opus 5.5 with maximum thinking effort, and it
delegates interactive proofs to prover subagents of two tiers, Claude Sonnet 5.5 and
Opus 5.5, both with high effort.
The \tlaps harness has no subagents, so we run it in the same configuration
as our main agent.
To prevent cheating, our agent runs in a sandbox that denies network access
except to the model's API and hides other benchmarks and their proofs.
For each run, we report the cost of all model calls, including those of
subagents, and the total running time.

\begin{table}[t]
\centering
\footnotesize
\setlength{\tabcolsep}{2.5pt}
\resizebox{\columnwidth}{!}{%
\begin{tabular}{@{}l@{\hspace{4pt}}c@{\hspace{5pt}}cc@{\hspace{5pt}}cc@{\hspace{5pt}}ccc@{}}
\toprule
 & & \multicolumn{2}{c}{LOC} & \multicolumn{2}{c}{\tlaps harness} & \multicolumn{3}{c}{\veil} \\
\cmidrule(lr){3-4}\cmidrule(lr){5-6}\cmidrule(l){7-9}
\head{Specification} & \head{Actions} & \head{\tla} & \head{\veil} & \head{\$} & \multicolumn{1}{c@{\hspace{5pt}}}{\head{time}} & \head{Clauses} & \head{\$} & \multicolumn{1}{c@{}}{\head{time}} \\
\midrule
Regular (83 specs) & & & & 382.98 & 38h\,18m & & 294.06 & 21h\,26m \\
FLASH & 32 & 575 & 765 & 45.91 & 5h\,02m & 110 & 14.66 & 2h\,57m \\
ZooKeeper (protocol) & 16 & 857 & 706 & \xmark\,124.27 & 12h\,00m & 155 & 110.85 & 6h\,30m \\
Cahill's SSI & 7 & 304 & 386 & 26.75 & 4h\,53m & 28 & 25.42 & 2h\,09m \\
Ivy TLB & 27 & 320 & 218 & 48.80 & 3h\,52m & 23 & 19.52 & 1h\,10m \\
OpenAddressing & 19 & 302 & 434 & 36.61 & 7h\,41m & 100 & 17.38 & 1h\,21m \\
etcd Raft (safety) & 24 & 496 & 671 & 110.55 & 11h\,10m & 108 & 21.48 & 2h\,10m \\
HashiCorp Raft & 22 & 570 & 691 & 120.09 & 12h\,00m & 113 & 42.38 & 2h\,32m \\
MongoDB transactions & 14 & 512 & 656 & 43.41 & 7h\,49m & 97 & 16.29 & 2h\,02m \\
CCF Raft & 19 & 842 & 800 & \xmark\,114.32 & 12h\,00m & 84 & 121.35 & 9h\,36m \\
\midrule
Total (92 specs) & & & & 1,053.69 & 114h\,43m & & 683.39 & 51h\,52m \\
\midrule
\midrule
MongoLoglessDynamicRaft$^{\dagger}$ & 4 & 98 & 99 & 5.44 & 23m & 8 & 3.87 & 22m \\
\bottomrule
\end{tabular}}
\caption{\tlapsbench: actions, model size, invariant clauses, cost, and agent
  time per specification (\xmark: not finished in twelve hours;
  $^{\dagger}$: not part of \tlapsbench).}
\label{tab:main}
\end{table}

\subsection{RQ1: Effectiveness and Cost}
\label{sec:rq1}

We run both systems on all 94 specifications.
Along the way, our pipeline uncovers three previously unknown
violations, of safety properties in the ZooKeeper implementation and in
PirateShip, and of a liveness property in etcd Raft.
Their authors have confirmed all three.
The ZooKeeper violation needs five nodes and a trace of 134~steps, beyond what
is usually model-checked.
These violations may reflect real defects in the code, so we withhold the
details until they are fixed.
We keep the safety properties of etcd Raft as a task, so
\autoref{tab:main} reports the results on the remaining 92
specifications.

Our pipeline proves all 92, with all their safety and liveness
targets (\autoref{sec:temporal}), including ZooKeeper
(protocol) and CCF
Raft, which the \tlaps harness fails to prove within twelve hours.
On the 90 specifications proved by both, our pipeline costs 45\% less (\$451
vs.\ \$815),
and finishes 2.5$\times$ faster (2,146 vs.\
5,443 minutes in total).

\begin{figure}[t]
\centering
\includegraphics[width=\columnwidth]{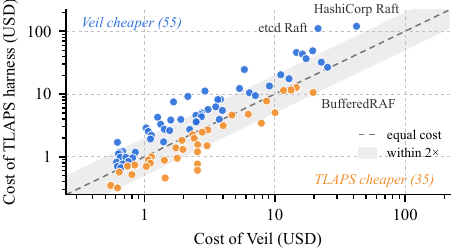}
\caption{Cost on the 90 specifications proved by both systems (log
  scale); the grey band marks a factor of two.}
\label{fig:rq1-cost}
\end{figure}

\begin{figure*}[t]
\begin{minipage}[t]{\dimexpr0.5\textwidth-0.5\columnsep}
\captionsetup{type=figure}%
\vspace{0pt}\centering
\includegraphics[width=\linewidth]{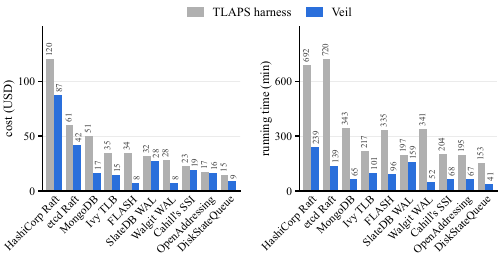}
\caption{Cost and time of proving the given invariants.}
\label{fig:given}
\end{minipage}\hfill
\begin{minipage}[t]{\dimexpr0.5\textwidth-0.5\columnsep}
\captionsetup{type=table}%
\vspace{0pt}\centering
\footnotesize
\setlength{\tabcolsep}{2.5pt}
\resizebox{\linewidth}{!}{%
\begin{tabular*}{311.16pt}{@{}r@{\hspace{4pt}}l@{\extracolsep{\fill}}rrrrrrr@{}}
\toprule
& & & \multicolumn{3}{c}{VCs closed by} & \multicolumn{3}{c}{SMT-only replay} \\
\cmidrule(lr){4-6}\cmidrule(l){7-9}
\head{\#} & \head{Specification} & \head{VCs} & \head{SMT} & \head{Framing} & \head{Interactive} & \head{SMT fails} & \head{Framing (s)} & \head{SMT (s)} \\
\midrule
1 & Tencent Paxos & 57 & 53 & 0 (0\%) & 4 & 0\,/\,0 & 0 & 0 \\
2 & CCF Raft & 1,655 & 750 & 718 (43\%) & 187 & 43\,/\,718 & 51 & 1,591 \\
3 & HashiCorp Raft & 1,582 & 650 & 883 (56\%) & 49 & 6\,/\,883 & 48 & 648 \\
4 & ZooKeeper & 2,365 & 1,756 & 359 (15\%) & 250 & 6\,/\,359 & 30 & 424 \\
5 & Bosco & 110 & 86 & 22 (20\%) & 2 & 0\,/\,22 & 0.5 & 12 \\
6 & Sailfish & 78 & 67 & 4 (5\%) & 7 & 0\,/\,4 & 0.1 & 19 \\
7 & OpenAddressing & 1,437 & 1,000 & 408 (28\%) & 29 & 0\,/\,408 & 8 & 110 \\
8 & MongoDB & 1,354 & 552 & 786 (58\%) & 16 & 7\,/\,786 & 81 & 991 \\
9 & Walgit WAL & 1,086 & 616 & 455 (42\%) & 15 & 2\,/\,455 & 23 & 320 \\
10 & SlateDB WAL & 2,443 & 1,076 & 1,366 (56\%) & 1 & 59\,/\,1,366 & 49 & 1,811 \\
\midrule
\multicolumn{2}{@{}l}{Total} & 12,167 & 6,606 & 5,001 (41\%) & 560 & 123\,/\,5,001 & 290 & 5,925 \\
\bottomrule
\end{tabular*}}
\caption{How verification conditions (VCs) are closed (left), and the SMT
  solver on the VCs closed by goal framing (right).}
\label{tab:framing}
\end{minipage}

\vspace{10pt}
\captionsetup{type=figure}\centering
\includegraphics[width=\textwidth]{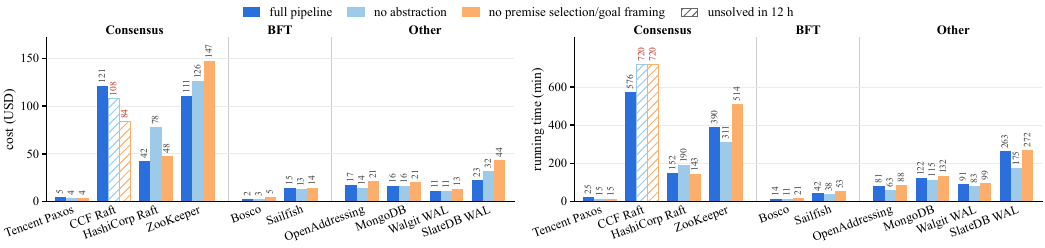}
\caption{Cost (left) and running time (right) of the full pipeline and of its ablations (\autoref{sec:rq3} and \autoref{sec:rq4}).}
\label{fig:ablation}
\end{figure*}

\autoref{fig:rq1-cost} breaks this comparison down by specification.
On easier specifications, the two systems are close.
On the 60 specifications where the \tlaps harness spends less than
\$5, our pipeline spends \$108 instead of
\$117.
The gap widens on harder specifications.
On the 19 specifications on which the \tlaps harness spends more than
\$10, our pipeline spends \$293 against \$620, a
reduction of more than half (53\%).

We also compare against \ithreedp~\cite{CaoWYWCM26} on the hardest
specification of its suite,
MongoLoglessDynamicRaft~\cite{schultz2022plain}, which is much smaller than the
other models in \autoref{tab:main}.
On the same machine and configuration, \ithreedp takes 43 minutes and
\$3.18, the \tlaps harness 23 minutes and \$5.44, and our pipeline 22 minutes
and \$3.87.
The costs are comparable, but \ithreedp takes twice as long, and its invariant
covers only \emph{three} servers.
With four, it is not inductive: a conjunct requires each server in a primary's
configuration to have no newer configuration or a higher term, but two servers
can adopt a newer term and configuration without deposing the primary, and
then pass the configuration to a third.
Our invariant and that of the \tlaps harness hold for an arbitrary number of
servers.

\answer{RQ1} Our pipeline proves every specification of \tlapsbench whose
property holds, including two that the \tlaps harness cannot prove within
twelve hours, and finds three previously unknown violations.
On the specifications that both prove, our pipeline costs 45\% less and runs
2.5$\times$ faster, and its advantage grows with the size of the
protocol.

\subsection{RQ2: Proving with a Multi-modal Verifier}
\label{sec:rq2}
\looseness=-1
The multi-modality of \veil lets us combine SMT automation with the automation
of \lean.
We therefore ask whether, once a correct invariant is found, closing the proof
costs less in \veil than in \tlaps, whose proofs are mostly discharged by SMT backends.
We use the 10~most expensive specifications that the \tlaps harness proves in \autoref{sec:rq1},
and take the inferred inductive invariants.
We use \tlaps to prove that they are inductive, and do the same in \veil with our
extensions, after translating the invariants to \veil's syntax.
We disable subagents in both systems and let a single agent, Claude Opus 5.5
with maximum thinking effort, do all the work.

As shown in \autoref{fig:given}, our extension of \veil is cheaper on every
specification, 40\% cheaper overall
(\$248 against \$416), and takes under a third of the time
of \tlaps{}\@.
However, cost varies widely between runs: for MongoDB,
the \tlaps harness spends more on this proof alone
(\$51) than on the invariant inference (\$43 in \autoref{tab:main}).
Hence, multi-modal verification pays off when SMT solvers struggle
with large invariants.

\answer{RQ2} Once the invariant is known, \veil closes the proof at
40\% lower cost and in less than a third of the time.

\subsection{RQ3: Impact of Abstraction}
\label{sec:rq3}

To measure the effect of abstraction, we select 10 specifications of
\tlapsbench, of varying difficulty and from different domains
(\autoref{fig:ablation}).
Four are consensus algorithms: Tencent's Paxos, HashiCorp Raft, the Raft
variant of Microsoft's CCF, and ZooKeeper's Zab.
Two are Byzantine fault-tolerant protocols from the community collection of
\tla examples, Bosco and Sailfish.
The other four are \tlc's open-addressing fingerprint set, MongoDB's
distributed transactions, and two write-ahead logs over object storage, Walgit
and SlateDB.\footnote{We use SlateDB with the repair described in \tlapsbench~\cite{TLAPSBench}.}

\autoref{fig:ablation} shows the comparison between our full pipeline and one that skips the abstraction
round-trip.
Abstraction yields a substantial improvement on four specifications, CCF Raft,
HashiCorp Raft, ZooKeeper, and SlateDB\@.
The clearest difference is on CCF Raft.
Without abstraction, the pipeline does not prove it within twelve hours, while
the full pipeline proves it in 9.6 hours.
For CCF Raft, the agent adds ghost variables, abstracts the queue of messages
that each server receives into a bag, and removes dead code.
Without these rewrites, the agent concludes after 7.5 hours that it
cannot finish within the twelve-hour time limit.

Abstraction does not help on every specification: on protocols with
fine-grained concurrency, such as OpenAddressing, our rewrites do not simplify
the main difficulty, the interleaving of concurrent operations on a shared
table.
The overhead is then small: on the four specifications where it does
not lower the cost, it adds only \$1.6 and ten minutes on
average.

\begingroup\interlinepenalty=10000
\answer{RQ3} The abstraction round-trip is particularly effective on consensus
protocols, where it lowers the cost by up to 45\% and makes CCF Raft
provable at all; where it does not help, its overhead is small (\$1.6 on average).
\par\endgroup

\subsection{RQ4: Premise Selection and Goal Framing}
\label{sec:rq4}

To measure the effect of premise selection and goal framing
(\autoref{sec:harness}), we take the 10 specifications of \autoref{sec:rq3} and
compare the full pipeline with a configuration that disables both techniques.
As \autoref{fig:ablation} shows, without them the pipeline does not prove CCF
Raft within twelve hours.
On the other 9 specifications, premise selection and goal framing
lower the total cost from \$317 to \$243 (24\%).
With both enabled, the agent tends to rerun the SMT solver on all
verification conditions several times, each time selecting different premises.
Such sweeps cost few tokens but take solver time, so the cost drops considerably more
than the running time does.

To see where the savings come from, \autoref{tab:framing} breaks down how
the verification conditions (VCs) of the final invariants are closed in the
runs of the full pipeline.
Together, the SMT solver and goal framing close 95.4\% of them, and
only 560 (4.6\%) need an interactive proof.
Goal framing alone closes 5,001 (41\%) without calling
the solver.
Replaying these framed VCs with the SMT solver alone fails on 123 of
them (2.5\%), due to a timeout or an encoding failure, and takes
20$\times$ as long on the rest (5,925 against 290
seconds).

\begin{table*}[t]
\begin{minipage}[t]{\dimexpr0.5\textwidth-0.5\columnsep}
\captionsetup{type=table}\vspace{0pt}
\centering
\footnotesize
\setlength{\tabcolsep}{2.5pt}
\resizebox{\columnwidth}{!}{%
\begin{tabular}{@{}r@{\hspace{4pt}}l@{\hspace{4pt}}c!{\hspace{1.83pt}}cc!{\hspace{1.83pt}}cc!{\hspace{1.83pt}}cc!{\hspace{1.83pt}}cc@{}}
\toprule
 & & & \multicolumn{2}{c}{Full} & \multicolumn{2}{c}{No theorems} & \multicolumn{2}{c}{No proof mode} & \multicolumn{2}{c@{}}{Syntax only} \\
\cmidrule(lr){4-5}\cmidrule(lr){6-7}\cmidrule(lr){8-9}\cmidrule(l){10-11}
\head{\#} & \head{Specification} & \head{Targets} & \head{\$} & \head{time} & \head{\$} & \head{time} & \head{\$} & \head{time} & \head{\$} & \multicolumn{1}{c@{}}{\head{time}} \\
\midrule
1 & FLASH & 8 & 6.85 & 36m & 8.37 & 50m & 17.33 & 1h\,10m & 18.57 & 2h\,00m \\
2 & Ivy TLB & 1 & 18.41 & 1h\,03m & 22.90 & 1h\,01m & 20.84 & 57m & 22.70 & 57m \\
3 & Hybrid rel.\ broadcast & 2 & 6.45 & 19m & 10.54 & 24m & 8.06 & 21m & 9.76 & 23m \\
4 & Alternating bit & 1 & 9.62 & 30m & 9.33 & 29m & 11.83 & 33m & 10.73 & 30m \\
5 & Peterson & 1 & 4.23 & 11m & 5.01 & 13m & 6.94 & 21m & 7.30 & 20m \\
\midrule
\multicolumn{2}{@{}l}{Total} & 13 & 45.56 & 2h\,40m & 56.15 & 2h\,56m & 65.00 & 3h\,22m & 69.06 & 4h\,10m \\
\multicolumn{2}{@{}l}{Geo.\ mean vs.\ Full} & & & & 1.23$\times$ & 1.12$\times$ & 1.48$\times$ & 1.31$\times$ & 1.58$\times$ & 1.44$\times$ \\
\bottomrule
\end{tabular}}
\caption{Cost and agent time of the liveness proofs with the full LTL library,
  without its theorems, without its proof mode, and with its syntax only. Every
  run proves all targets.}
\label{tab:lentil-ablation}

\end{minipage}\hfill
\begin{minipage}[t]{\dimexpr0.5\textwidth-0.5\columnsep}
\captionsetup{type=table}\vspace{0pt}
\centering
\footnotesize
\setlength{\tabcolsep}{2.5pt}
\resizebox{0.995\columnwidth}{!}{%
\begin{tabular}{@{}r@{\hspace{5pt}}llcclcc@{}}
\toprule
\head{\#} & \head{Protocol} & \head{Source} & \head{Actions} & \head{Clauses} & \head{Validated by} & \head{\$} & \multicolumn{1}{c@{}}{\head{time}} \\
\midrule
1 & Ben-Or~\cite{KonnovBenOr} & \tla (\apalache)  &  4 & 21 & \tlc parity          & 6.18  & 44m \\
2 & Tendermint~\cite{Konnov26Tendermint} & \tla (\apalache) & 11 & 22 & \tlc parity & 4.71  & 26m \\
3 & HotStuff~\cite{JehlHotStuffIvy} & \tla (\tlaps) &  2 & 17 & \tlc parity          & 3.58  & 22m \\
4 & DAG-Rider~\cite{BertrandGRSS25} & \tla (\tlaps) &  6 & 23 & \tlc parity          & 5.62  & 56m \\
5 & Bullshark~\cite{BertrandGRSS25} & \tla (\tlaps) &  6 & 22 & \tlc parity          & 8.14  & 1h\,30m \\
6 & Cordial Miners~\cite{BertrandGRSS25} & \tla (\tlaps) &  3 & 29 & \tlc parity          & 7.70  & 1h\,01m \\
7 & Mysticeti~\cite{DanezisKS26} & \lean            &  3 & 14 & diff.\ testing & 5.21  & 53m \\
8 & Dugong~\cite{DanezisKS26} & \lean            &  3 & 4 & diff.\ testing & 8.23  & 35m \\
9 & Hydrozoan~\cite{YuKS26} & \lean                 &  3 & 22 & equiv.\ proof    & 8.68  & 1h\,04m \\
\midrule
10 & PBFT~\cite{HowardPBFTTLA} & \tla (\tlc)   & 20 & -- & \tlc parity          & \multicolumn{2}{c}{violation (44 steps)} \\
11 & Tenderbake~\cite{TezEdgeTenderbake} & \tla (\tlc) & 14 & -- & \tlc parity          & \multicolumn{2}{c}{violation (26 steps)} \\
\bottomrule
\end{tabular}}
\caption{BFT case studies and the cost of their proofs.}
\label{tab:bft}
\end{minipage}
\end{table*}

\answer{RQ4} Premise selection and goal framing lower the cost by
24\%.
Goal framing closes 41\% of the verification conditions without
the SMT solver, and 20$\times$ faster.

\subsection{RQ5: Impact of the LTL Library}
\label{sec:rq5}

Proving liveness does not require a dedicated library.
For example, ``every request is eventually granted'' can be stated directly on
an execution, an infinite sequence of states $s_0, s_1, \ldots$, as
$\forall i.\ \mathit{req}(s_i) \to \exists j \ge i.\ \mathit{grant}(s_j)$,
much as the \lean proofs of Dugong~\cite{DanezisKS26} quantify over rounds and
slots.
Since our library embeds LTL formulas shallowly, as predicates on executions,
an agent could do without its proof mode, by unfolding the temporal operators
into such quantifiers, and without its theorems, by deriving the rules it
needs.
For five \tlapsbench specifications with liveness targets, we
compare proof cost and agent time across the four library configurations in
\autoref{tab:lentil-ablation}.
In each run, we give a single agent the specification's invariants, as in
\autoref{sec:rq2}, and tailor its instructions to the available library features.
The agent proves all targets in every configuration, but removing the proof
mode has a larger overall effect on proof cost than removing the theorems.
Relative to the full library, proofs cost on average 1.48$\times$ as
much without the proof mode and 1.23$\times$ as much without the
theorems.
Without the proof mode, the agent manually reduces the obligation to a goal
about states each time it applies a rule, a step it performs 33
times for FLASH\@.
Without the library's theorems, the agent proves its own, 3 to
22 per specification, only once per run: on FLASH, it applies its
7 theorems 53 times, but on hybrid reliable broadcast its
16 theorems only 18 times, so the cost grows most there
(1.63$\times$).

\answer{RQ5} The LTL library is not needed to prove these targets, but it
lowers the cost by 37\% and the agent time by 31\% on
geometric mean, mostly through its proof mode.

\vspace{-7pt}

\section{Case Studies in Byzantine Fault Tolerance}
\label{sec:case-studies}

Byzantine fault-tolerant (BFT) protocols can handle up to $f$ nodes that deviate
from the protocol arbitrarily, \eg, after being compromised, and they secure
deployments such as blockchains.
A single flaw can break safety for every participant, and
the usual ways to gain confidence fall short: pen-and-paper proofs have turned
out to be wrong~\cite{AbrahamGMAKM17}, and model checking scales only to small
configurations~\cite{KonnovLSW23}.

Machine-checked proofs of BFT protocols exist, but they are scattered across
tools~\cite{BondarevZY26}: \coq~\cite{RahliVVV18,ZhaoPGGS24,lido}, \tlaps,
and \lean.
Even closely related protocols end up apart: DAG-Rider and Bullshark were
proved in \tlaps~\cite{BertrandGRSS25}, while Mysticeti and its successors
were formalised in \lean with \mathlib~\cite{DanezisKS26,YuKS26}.
To see whether \veil can host them all, we ported eleven BFT protocols with
public formal models (\autoref{tab:bft}), keeping only each protocol and its
safety properties.
As in \autoref{sec:eval-setup}, the agent runs in a sandbox, here with access
only to the \veil port, so that it cannot see the sources' proofs.

We validated every port against its source.
For \tla sources, we compared the states reachable in \tlc and in \veil's model
checker, depth by depth, on small instances, and the proof obligations that
\tlaps and \veil generate for each safety property.
For \lean sources, we tested the port against the source's own executable
definitions.
For Hydrozoan, whose source is also in \lean, we went further and proved our
model equivalent to the source's definition.
The source defines the valid configurations of blocks directly, with no
transitions, while our model builds them one block at a time.
The proof shows that our model reaches exactly the valid configurations and
decides each as the source does.

Our pipeline proved the safety properties of the nine protocols at the top of
\autoref{tab:bft}, each within an hour and a half and under \$10.
For the other two, it found violations: a 44-step trace that breaks
the safety property of the PBFT model~\cite{HowardPBFTTLA}, and a
26-step trace for the Tenderbake model~\cite{TezEdgeTenderbake}.
Neither model had a proof, and neither can be model-checked exhaustively.
Both flaws were in the models, and the protocols were unaffected; we have
reported them to the authors.

These case studies show that a single tool can host BFT proofs that used to be
spread over many tools, for a few dollars each, and that attempting a proof exposes
modelling errors that bounded model checking had left unnoticed.

\vspace{-7pt}

\section{Related Work}
\label{sec:related}

We compare with the most closely related work along three lines: frameworks
for verifying distributed protocols, automated inference of their invariants,
and combinations of automated and interactive reasoning in one tool.

\paragraph{Frameworks for protocol verification.}
There is a long history of mechanised proofs of distributed protocols, notably
in frameworks embedded in \coq~\cite{Coq-manual}:
\verdi~\cite{WilcoxWPTWEA15,WoosWATEA16}, \tname{Disel}~\cite{SergeyWT18},
\tname{Velisarios}~\cite{RahliVVV18}, \tname{Aneris}~\cite{krogh2020aneris},
\tname{Grove}~\cite{Sharma0TKZ23}, and \tname{Bythos}~\cite{ZhaoPGGS24}.
These frameworks are \emph{foundational}: a proof in them is stated against
the semantics of the protocol and is checked by the kernel of the proof
assistant, so that no other tool has to be trusted.
On the downside, every invariant and every proof step is written by hand.
For an LLM, this manual effort translates into tokens: recent agent-written
\lean proofs of consensus protocols take more than 100~kLOC
each~\cite{DanezisKS26,BurgelinGHHKPVV26}.

Verifiers backed by SMT solvers reduce this effort, making different trade-offs.
\ironfleet~\cite{HawblitzelHKLPR15} in \dafny~\cite{Leino10}, and
\verus~\cite{VerusSOSP24}, to which \ironfleet's key-value store was later
ported, are not foundational: their results depend on the correctness of the
verifier and the solver~\cite{VerusSOSP24}, both of which are unverified and
part of the TCB\@.
\ivy~\cite{PadonMPSS16,McMillanP20} and \mypyvy~\cite{MypyvyCAV24} make the
solver's behaviour predictable by confining specifications to the decidable
EPR fragment~\cite{PiskacMB10}, which Paxos fits only after a manual
re-encoding~\cite{Padon-al:OOPSLA17}.
\tla~\cite{Lamport02} has no such restriction and, as of now, has the largest
corpus of industrial specifications~\cite{tlaexamples}, which is
why most of our benchmarks originate there.
Its proof system, \tlaps~\cite{CousineauDLMRV12}, trusts the translations of
proof obligations to a fixed set of backend provers, and leaves model checking
to separate tools~\cite{YuML99,apalache,OtoniFKKMOPTK26}.

We chose \veil~\cite{VeilPaper} because it is foundational and automated at
once, being a verifier that is itself verified.
Its model checker~\cite{Lace26}, its verification-condition
generator~\cite{LoomPOPL26}, and
\lean's interactive proofs work with the same definition of a protocol and
are connected by \lean theorems, while it also supports reconstruction of
SMT proofs from certificates~\cite{mohamed2025leansmtsmttacticdischarging}.

\paragraph{Automated invariant inference.}
A long line of tools infers inductive invariants by enumerating or
generalising first-order
formulas~\cite{Ma-al:SOSP19,Koenig-al:PLDI20,Hance-al:NSDI21,Goel-al:NFM21,yao2021distai,YaoTGN22,Koenig-al:TACAS22,Frenkel-al:CAV24,YangPS25}.
These tools accept only protocols encoded in decidable logic, and their cost
grows with the size of the formula space: \duoai~\cite{YaoTGN22}, which
dominates its predecessors, needs over seven hours for Fast Paxos and runs out
of memory on Vertical Paxos.
Moreover, the Paxos variants solved by \duoai and
\swiss~\cite{Hance-al:NSDI21} are the models of Padon
\etal~\cite{Padon-al:OOPSLA17}, which had already been rewritten into EPR
by experts, together with their hand-written invariants.
Inference thus rediscovers invariants known to exist in EPR.

Only \kondo~\cite{ZhangHKCP24} and \basilisk~\cite{Zhang-al:OSDI25} target
protocols defined in a natural style, with arithmetic and collections.
They derive invariants of a fixed shape, such as \emph{provenance invariants},
from the syntax of the protocol's steps.
Both tools are extensions of the \dafny verifier and inherit its large
trusted computing base.
In addition, the user still writes the proof that the derived invariants imply
safety (444 lines for Paxos), and both of them support only crash faults.

For \tla, \tname{Endive}~\cite{schultz2022plain} searches over user-provided
predicates on a finite instance of a protocol.
\ithreedp~\cite{CaoWYWCM26} replaces these predicates with clauses proposed by
an LLM within an IC3-style search, and solves all 29 of its benchmarks.
Like \tname{Endive}, it checks inductiveness on a finite instance only: the
proof for the unbounded protocol is a separate \tlaps development (over 3,000
lines for its largest benchmark) outside the tool, and liveness is out of scope.
\tlapsbench~\cite{TLAPSBench}, closest to our harness, leaves inference and
proof to a \tlaps agent.

In \veil, a candidate invariant is tested, checked for the unbounded protocol,
and proved in one tool, so the invariant that the agent finds is the one
certified by \lean's kernel.
Inferring it for an abstraction of the protocol (\autoref{sec:abstraction})
keeps the search cheap, and temporal properties have their own proof mode
(\autoref{sec:temporal}).
\tname{Sift}~\cite{Ma-al:ATC22} also uses refinement to make inference
tractable, but top-down: its user writes every layer between the most
abstract and the concrete model, and its refinement proofs, done by \ivy and
its solver, are not foundational.
Our round-trip works bottom-up: the agent derives abstractions on demand,
and each step is a \lean theorem.

\paragraph{Combining automated and interactive proofs.}
Agentic pipelines for auto-active verifiers, such as those for
\dafny~\cite{MisuLM024,SunSPB24} and
\verus~\cite{YangLMYCGHLLLYZ25,VeriStruct26,SunFKJNWDB26}, rely on an SMT solver as the only
way to discharge proofs, so that an obligation the solver cannot prove must be
adapted.
In a \emph{multi-modal} verifier~\cite{LoomPOPL26,VeilPaper,VelvetPaper26},
SMT is just one mode of automation, next to testing and interactive proofs
derived from the same semantics inside a proof assistant.
\tname{LeetProof}~\cite{LeetProof26} built the first agentic pipeline around
\velvet, a multi-modal \dafny-style~\cite{Leino10} verifier embedded in \lean,
staging the
synthesis of sequential programs so that each stage uses the cheapest mode that
can validate it.
We follow the same principle for protocols, where the artefact to synthesise is
an inductive invariant, and we extend the verifier itself, while
\tname{LeetProof} uses \velvet as is.

Such verified extensions are possible because \veil is ``just'' a \lean library.
Our rules for refinement (\autoref{sec:abstraction}) and the temporal proof
mode (\autoref{sec:temporal}) are \lean theorems with their tactics, so they keep the guarantees foundational
and do not enlarge the trusted computing base, unlike a new backend added to
\tlaps or \verus.
Two efforts concurrent with ours have extended \veil in the same way, at
its opposite ends.
At the backend, \tname{Lasso}~\cite{Lasso26} has contributed a model checker
for temporal properties under fairness, itself verified in \lean.
At the frontend, the \quint verifier~\cite{QuintPaper} has recently adopted \veil as a
backend: its specifications are embedded in \lean, where they are model-checked
and their properties are proved~\cite{QuintLean26}.

\vspace{-5pt}

\section{Conclusion and Future Work}
\label{sec:conclusion}

We have presented an approach for efficient agentic verification of distributed
protocols, which operates on their models.
The natural next step is to obtain verified \emph{implementations}, and we
see three ways to accomplish this.
First, one could prompt an LLM to build an unverified translator from \veil
models into a runnable language, in the spirit of the extraction from \ivy to
C++~\cite{TaubeLMPSSWW18} and of the compilation of \tla-style models to Go by
\tname{PGo}~\cite{HackettHCDB23}.
Second, one could run the executable encoding of a model that \veil's model
checker already uses~\cite{Lace26}, extended with networking, which would give a
verified implementation, albeit hardly the most efficient one.
The third way, which we find the most interesting, is to compile \veil models
into implementations in realistic languages such as Rust and Go by refinement,
in the style of relational compilation~\cite{PitClaudel22}.
This way requires defining formal semantics of these languages in \lean, which
we leave to future work.

\bibliographystyle{plainurl}
\bibliography{references}

\end{document}